\documentclass[a4paper,11pt]{article}
\usepackage{jcappub}
\usepackage{amsmath}
\usepackage{enumerate}
\usepackage{natbib}
\usepackage{url}
\usepackage{xcolor}
\usepackage{comment}
\usepackage{orcidlink}

\usepackage{booktabs}
\usepackage{multirow}
\usepackage{makecell}

\newcommand{\lya}{\mathrm{Ly}\alpha}

\defcitealias{Wyatt26_PH}{W+26}

\title{Lyman-$\alpha$ emitter clustering in 3 dimensions during the epoch of reionization: forecasts for the Nancy Grace Roman Space Telescope}

\author[a]{Michael M. Wyatt\orcidlink{0009-0008-7752-7800}}
\affiliation[a]{Department of Physics and Astronomy, University of California, Los Angeles, CA, USA}

\author[b]{Nikolaos Triantafyllou\orcidlink{0009-0003-8609-4529}}
\affiliation[b]{Scuola Normale Superiore, 56126, Pisa, PI, Italy}

\author[a]{Steven R. Furlanetto\orcidlink{0000-0002-0658-1243}}

\author[c,b]{Andrei Mesinger\orcidlink{0000-0003-3374-1772}}
\affiliation[c]{Department of Physics and Astronomy ``Ettore Majorana”, University of Catania, Catania, Italy}

\emailAdd{michael.wyatt@physics.ucla.edu}

\abstract{

We compare the constraining power of various observational strategies possible with the Nancy Grace Roman Space Telescope on the global neutral fraction of the IGM $x_{\rm HI}$ during the Epoch of Reionization using the 3-dimensional clustering of $\lya$ emitters (LAEs). We forward model LAEs using a suite of \texttt{21cmFAST} simulations. We focus our analysis on the Betti-0 curve, a fundamental summary statistic in persistent homology that characterizes the topology of a point set, which we have previously shown provides similar or better constraints compared with other popular summary statistics in a SILVERRUSH-like narrowband survey. We apply the Betti-0 curve and topological data analysis to the 3-dimensional clustering of LAEs for constraining reionization for the first time. Using our fiducial mock observations, we find that a 30 day exposure can can constrain $x_{\rm HI}$ to within $\lesssim 10\%$ (in absolute terms), while 10 day exposures can constrain $x_{\rm HI}$ to within $\lesssim 20\%$. In cases with less optimistic LAE number densities, 30 day exposures still constrain $x_{\rm HI}$ to within $\lesssim 15\%$, while 10 day exposures only provide meaningful constraints if reionization is more than halfway complete. In either case, at fixed exposure times we find that smaller area, deeper surveys by Roman provide better constraints, despite the increased uncertainty due to cosmic variance. We also find that the Betti-0 curve provides up to $\sim 20$--$30\%$ (in relative terms) better constraints compared with the 2 point correlation function and void probability function. We show that the friends-of-friends clusters quantified by the Betti-0 curve have a correspondence with ionized bubbles, providing an intuitive interpretation of the Betti-0 curve and indicating that the Betti-0 curve and friends-of-friends clustering show promise as morphological constraints.
}

\begin{document}
\maketitle
\flushbottom

\section{Introduction}

The epoch of reionization (EoR) is a watershed moment when the first stars and galaxies permanently transformed the Universe by growing enormous ionized bubbles around themselves, eventually ionizing the entire intergalactic medium (IGM). The timing and morphology of these bubbles depend on fundamental properties of the luminous sources creating them~\cite{Furlanetto06}, making constraints of the EoR one of the most promising avenues for understanding the first complex structures in the Universe. Among the most effective observational probes to this end are Lyman-$\alpha$ ($\lya$) emitting galaxies (LAEs). The extremely high optical depth of the neutral IGM to $\lya$ photons means that $\lya$ emission is visible only within sufficiently large bubbles, which allow the photons to redshift away from resonance before encountering neutral gas. This makes LAEs tracers of both the timing (often parametrized through the global neutral fraction $x_{\rm HI})$ and morphology of the ionized bubbles.

LAEs tend to become more clustered earlier in reionization (at higher values of $x_{\rm HI}$) as they are only visible in increasingly rare, large ionized bubbles, which themselves tend to exist in the most overdense regions with a higher density of galaxies. Importantly, because the visibility of LAEs is modulated by bubbles, the evolution of this clustering should proceed more rapidly than that of the underlying galaxy population, making the effect distinguishable from evolution in the galaxy clustering alone \cite{Furlanetto06, McQuinn07, Mesinger08_early}. 

A number of summary statistics have been proposed to characterize this clustering. Likely the most popular is the the two-point correlation function (2PCF), or angular correlation function in 2-dimensions (ACF; \cite{Furlanetto06, Kashikawa06, McQuinn07, Mesinger08_early}), which has been used to constrain $x_{\rm HI}$ using data from the Subaru telescope \cite{McQuinn07, Ouchi10, Sobacchi15}, and more recently specifically using the SILVERRUSH survey \cite{Ouchi18, Umeda25}, comprised of LAEs selected using narrowband images from the Hyper Suprime-Cam Subaru Strategic Program (HSC-SSP; \cite{HSCSSP_design, HSCSSP_I, HSCSSP_II, HSCSSP_III}). However, the modulation of the visibility of LAEs is non-Gaussian. This is because the ionization field itself is approximately discrete as it is comprised of ionized bubbles with sharp boundaries. Because these ionized bubbles modulate the distribution of the LAEs, the resulting LAE distribution is also highly non-Gaussian. As such, the 2PCF/ACF is not sufficient to fully characterize this distribution, and other statistics have been proposed to take advantage of this non-Gaussianity, including the counts-in-cells and void probability function (e.g., \cite{Kashikawa06, McQuinn07, Mesinger08_early, Perez21, Gangolli21}), and persistent homology and the Betti-0 curve \cite{Wyatt26_PH}, both of which have been shown to improve constraints in certain survey scenarios (\cite{Gangolli21, Wyatt26_PH}).

In addition, because LAEs in existing SILVERRUSH surveys are selected using narrowband filters, the analyses have been limited to 2-dimensional clustering, projected along the line-of-sight, of sources in a narrow redshift range. However, spectroscopic follow-ups of these sources using the Prime Focus Spectrograph are nearly complete \cite{Greene22}, and the recently-launched Nancy Grace Roman Space Telescope will be capable of spectroscopic surveys of LAEs in the first half of the EoR ($z \gtrsim 7$). These developments will soon make it possible to map wide-area 3-dimensional distributions of LAEs across wide ranges in redshift.

In a previous work, we introduced the Betti-0 curve, a popular statistic from topological data analysis, as a summary statistic for constraining $x_{\rm HI}$ (\cite{Wyatt26_PH}; hereafter \citetalias{Wyatt26_PH}). The Betti-0 curve is the count of the number of independent clusters formed using the friends-of-friends method as a function of the linking length. As the clustering of LAEs changes throughout the EoR, the value of this curve will change at different scales, rendering it a sensitive probe of the EoR. In the context of a 2-dimensional, SILVERRUSH-like survey, we showed that the Betti-0 curve provides similar or better constraints on $x_{\rm HI}$ compared with the void probability function (VPF) and angular correlation function. In this work we expand the Betti-0 to 3-dimensions and provide forecasts for realistic surveys possible with Roman. Using a Fisher analysis and accounting for uncertainties due to cosmic variance, we quantify the uncertainties on $x_{\rm HI}$ possible with a variety of exposure times and survey areas. In section \ref{s:summaries}, we summarize the 3-dimensional summary statistics and introduce the 3-dimensional Betti-0 curve. In Section \ref{s:methods} we discuss the simulations and forward modeling procedure, and the hypothetical surveys considered in this work, as well as define the Fisher information. In Section \ref{s:results}, we show our results, including the optimal survey strategy for constraints of $x_{\rm HI}$, and, for a selection of fiducial surveys: a comparison of the performance of the Betti-0 curve to the other 3-dimensional clustering statistics, the effect of redshift uncertainties due to the spectral resolution of the WFI grism, the effect of redshift width on constraints of $x_{\rm HI}$, and the improvements to constraints when considering the full 3-dimensional distribution of LAEs as compared with the 2-dimensional distribution  (in the plane of the sky). In Section \ref{s:discussion} we show that there is a correspondence between the clusters formed using the friends-of-friends method (which are counted by the Betti-0 curve) and the ionized bubbles, providing intuition as to why the Betti-0 curve works as a constraint on the EoR. Finally, we conclude in Section \ref{s:conclusion}.

Throughout this work we adopt the cosmology of \cite{planck_20} with $h = 0.6766$, $\Omega_{\rm m} = 0.30966$, and $\Omega_{\rm b} = 0.04897$.

\section{Clustering Summary Statistics in 3-Dimensions}\label{s:summaries}

In this section we briefly discuss each of the summary statistics considered in this work, before discussing the 3-D Betti-0 curve in more detail.

\subsection{2-Point correlation function}
We use the estimator of \cite{Landy93} to compute the 2-point correlation function (2PCF):
\begin{equation}
    \xi(r) = \frac{DD(r)-2fDR(r)+f^2RR(r)}{f^2RR(r)},
\end{equation}
where $DD(r)$, $DR(r)$, and $RR(r)$ are the counts of LAE-LAE, LAE-random, and random-random pairs at a separation of $r$, and $f=N_D/N_R$ is the ratio of the number of LAEs to the number of random points. For each mock observation, we generate 100 times (50 times) as many random points as LAEs with a Poisson distribution over the same volume in the case of the 2PCF (ACF), ensuring that the random points are constrained to the same voxel grid as the LAEs. We use \texttt{Corrfunc} to compute pair counts \citep{Sinha20}. Convergence is discussed in Appendix \ref{A:conv}.

\subsection{Void probability function}
The 3-dimensional void probability function (VPF) is the fraction of randomly-placed spheres within the survey volume which contain no LAEs, as a function of the radius of the sphere. We follow an analogous procedure as in our previous work and compute the VPF averaged within bins of radii \cite{Wyatt26_PH}, and consider $10^5$ or $5\times10^5$ randomly-placed spheres in each case, depending on survey area, and $10^5$ randomly-placed circles when computing the statistic in 2 dimensions. Convergence is discussed in Appendix \ref{A:conv}.

\subsection{Betti-0 curve}
The Betti-0 curve represents the number of independent clusters of connected points as a function of the linking scale (see our previous work for more detail; \citetalias{Wyatt26_PH}). To compute the Betti-0 curve, one connects all points (in this case, LAEs) together which are separated by a distance~$\leq r$, as a function of this separation.\footnote{Throughout this work the scale at which the Betti-0 curve is computed corresponds to the Euclidean separation of points, the same convention commonly used in friends-of-friends.} This will create independent clusters of connected points often referred to as \textit{components}, and the Betti-0 curve is simply the number of such components as a function of the linking length $r$. This grouping scheme is analogous to using a friends-of-friends algorithm to connect LAEs, but as a function of the linking length. The extension of the Betti-0 curve to 3-dimensions is natural and comes at no significant additional computational cost, as the Betti-0 curve is defined only by the pairwise separation of points. Like the 2PCF and VPF, we consider the Betti-0 curve averaged within bins of radii, which helps to reduce non-Gaussianities in the statistic. 

\begin{figure*}
    \centering
    \includegraphics[width=0.9\linewidth]{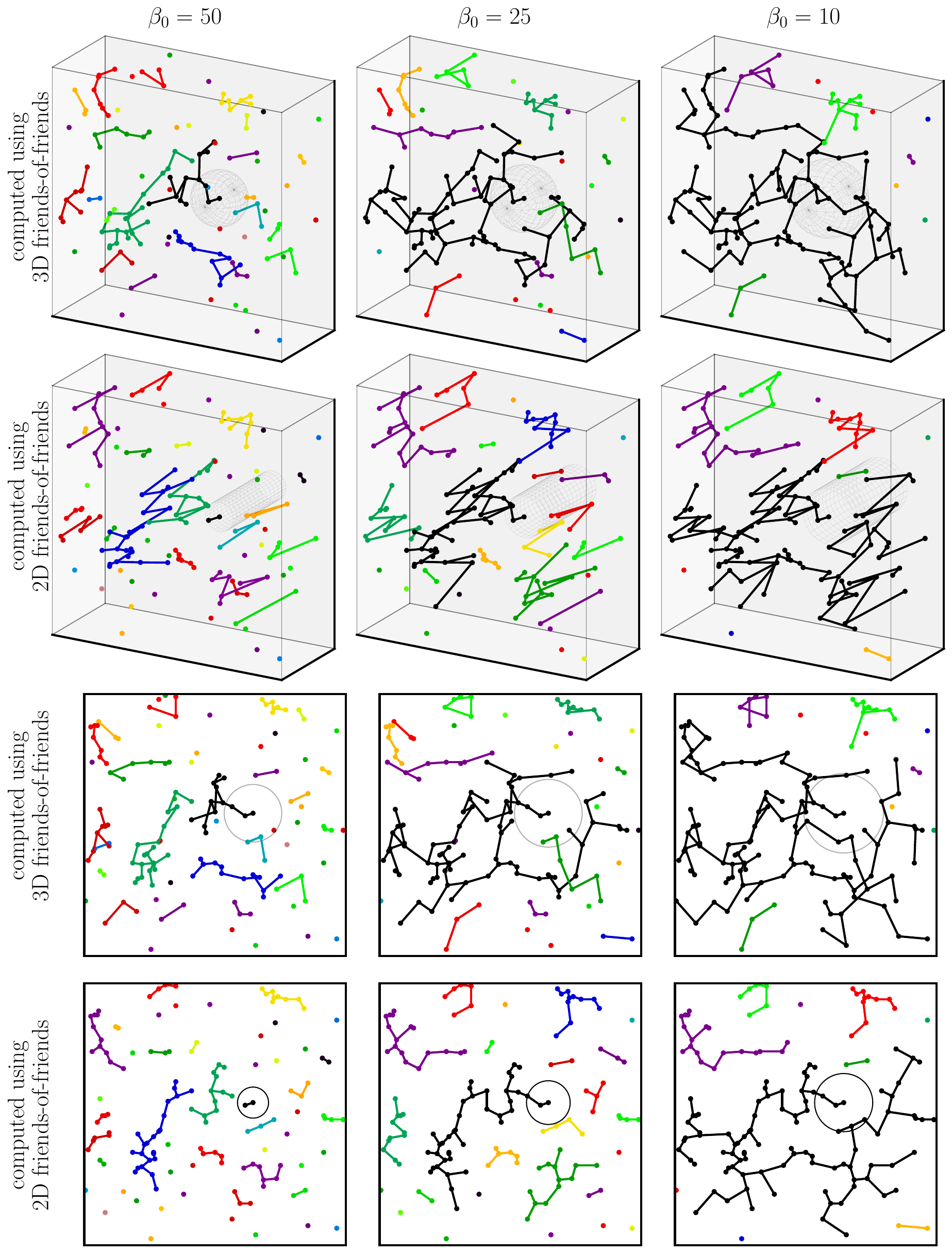}
    \caption{\textbf{A qualitative comparison of components considered when computing the Betti-0 curve using 2- and 3-dimensional coordinates.} Each column shows a fixed number of components ($\beta_0$) for the same set of example LAEs considering their 3-dimensional separations, and their separation only in the plane of the sky (ignoring the redshift dimension). Top boxes show 3-dimensional plots of both sets of resulting components, and bottom panels show the same components projected onto 2-dimensions.}
    \label{fig:betti0_2_3}
\end{figure*}

In Figure \ref{fig:betti0_2_3} we show a comparison of the components that determine the Betti-0 curve in 2 and 3 dimensions. In this example, we consider components defined using the same set of LAEs, on the one hand using the full 3-dimensional coordinates within a box of size $300\times300\times120\, \text{cMpc}$, and on the other, computed using their separation only in the first two dimensions (i.e., collapsing their positions along the line of sight).\footnote{For visual clarity, we show components connected with their minimum spanning trees (MSTs), which avoids any cycles of points connected together within a single component, and minimizes the total edge length within components. Using the MSTs in this figure avoids over-crowding the image with redundant edges while maintaining the same components counted by the Betti-0 curve.} We show the components \textit{plotted} in both 2 and 3 dimensions, \textit{computed} using both the 2- and 3-dimensional coordinates. For this comparison, we choose different linking lengths such that the 2- and 3-dimensional cases have the same number of components. For the 3-dimensional plots, we show the sphere and cylinder which represents the linking length in 3 and 2 dimensions. For comparison, we show circles of the same radii in the 2-dimensional plots. 

Comparing the two cases, it is clear that they result in different clusterings. When considering only the 2-dimensional distributions, LAEs tend to be incorrectly linked along the line-of-sight, resulting in different clusters. As the 3-dimensional case represents their spatial clustering more accurately, the clusters formed in such cases should be more constraining, which we find is the case (Section \ref{ss:2dvs3d}). The differences between clusters formed using 2- and 3-dimensional distributions should be more significant with larger slice widths. We find that 3-dimensional clusters have a close correspondence with ionized bubbles, which we discuss in detail in Section \ref{s:discussion}.

\section{Methods}\label{s:methods}

\subsection{Forward Models and Simulations}

Our forward modeling procedure is similar to that used in our previous work \citepalias{Wyatt26_PH}, but we summarize the steps here. The basis of our forward models is a suite of simulations (Triantafyllou et al. in prep.)\footnote{\url{https://github.com/21cmfast/21cmFAST/tree/2025-database-runs}} run using the semi-numerical simulation \texttt{21cmFASTv4} \citep{Mesinger11, Murray20, Davies25}. We use a subset of the suite comprised of 2,000 runs with identical cosmological and astrophysical parameters but random starting seeds. Parameter values are the fiducial values of \texttt{21cmFASTv4} and runs include both atomic cooling galaxies and molecular cooling galaxies when calculating inhomogeneous radiation fields (\cite{Qin20,Munoz22}).\footnote{For more details of the simulation suite see \cite{Triantafyllou26}.}

Each run produces a lightcone comprised of cubical voxels with side lengths of 1.5 cMpc, with a total cross sectional area of $300\times300 \, \text{cMpc}^2$. Each voxel has an associated redshift, neutral fraction, and density. At several discrete redshifts, each run also produces $300^3 \, \text{cMpc}^3$ coeval cubes of halo locations for halos with masses $> 10^{10} M_\odot$ along with associated stellar masses and star formation rates (SFRs). We assume that the SFR $\rho_\star$ of each galaxy is proportional to its UV-continuum luminosity density:
    $L_{\rm{UV}, \nu}(\dot{\rho}_\star) = \dot{\rho}_\star / \mathcal{K}_{\rm{UV}}$, 
where $\mathcal{K}_{\rm{UV}} = 1.15 \times 10^{-28} M_\odot$ yr$^{-1}$ / erg s$^{-1}$ Hz$^{-1}$ assumes a continuous mode star formation with a Salpeter IMF (e.g., \cite{Madau14, Sun16}).

With the UV luminosity in hand, we use the empirical model of \cite{Gagnon-Hartman26} to probabilistically assign each galaxy an emergent Ly$\alpha$ luminosity $L_{\alpha}$ (defined as the luminosity after leaving the interstellar/circumgalactic medium and prior to entering into the IGM) and velocity offset of Ly$\alpha$ compared with the rest frame of the galaxy $\Delta v$. With this model, the emergent $\lya$ luminosity and velocity offset are defined through a multivariate Gaussian conditioned on the UV-magnitude of the galaxy.

Finally, for each galaxy, we compute the total line center optical depth to Ly$\alpha$, $\tau$, by summing the contribution of each voxel to the optical depth along lines-of-sight towards lower redshifts out to a distance of 75 cMpc using the approximation of \cite{Miralda-Escude98} and the redshift, neutral fraction, and density of each voxel and the velocity offset of the $\lya$ emission. We ignore peculiar velocities when computing $\tau$, and assume that galaxies in voxels which are not fully ionized have $\tau = \infty$. Then, the attenuated (observed) $\lya$ luminosity of each galaxy is $L_{\alpha, \rm att} = L_\alpha \text{e}^{-\tau}$.

Throughout this work we consider observations at $z\sim7.2$ (see the following sections). As we wish to consider different possible global neutral fractions $x_{\rm HI}$, when performing the above procedure we take slices at fixed values of $x_{\rm HI}$ and take the central voxels of the slice to be at $z=7.2$, and assign voxel redshifts relative to this value (regardless of the redshift associated with that slice in the lightcone). We also use the halo coeval cube at the closest available redshift, in this case $z=7$. This choice is analogous to calibrating the ionizing efficiency of galaxies to a desired $x_{\rm HI}$, a common approximation in reionization models (e.g., \cite{Mesinger08_early, Davies22, Wyatt26}) as models of the EoR tend to be more sensitive to $x_{\rm HI}$ than redshift \citep{Furlanetto04, McQuinn07b}.

\subsection{Survey Strategies}
The Roman High Latitude Wide Area Survey will have a deep tier component including grism spectroscopy that covers a 19.2 deg$^2$ area, with a line flux limit of $f_{\rm lim} \approx 6 \times 10^{-17}$ erg s$^{-1}$ cm$^{-2}$. The Wide Field Instrument (WFI) grism covers 1.0--1.93 $\mu$m and so will be able to observe Ly$\alpha$ at $z \gtrsim 7.2$ \cite{Roman25}.
At $z=7.2$, the estimated line flux limit corresponds to a luminosity limit of $\log_{10}[L_{\rm lim}/\text{erg s}^{-1}] \sim 43.5 $. Selecting LAEs from our forward models uniformly above this luminosity limit at moderate global neutral fractions ($x_{\rm HI} \gtrsim 0.4$) within slices with widths of 120 cMpc (with areas of 3.75 deg$^2$ and widths of $\Delta z \sim 0.4$ at $z=7.2$) results in $\lesssim$ a few LAEs per slice, which is not sufficient for constraining $x_{\rm HI}$ with the aforementioned summary statistics.

Instead, we base our hypothetical observing strategies on the scenario proposed in \cite{Wold24}. The authors proposed a Roman LAE survey using a multiple position angle (PA) observational strategy, along with a novel data-cube search method for optimal recovery of LAEs, resulting in a $\lya$ flux--limited sample. In particular, we consider the proposed survey strategy with 25 PAs and a total exposure time of $69.4\, \text{h}$. Each PA has the same field center to maximize the area covered by all PAs. Though in reality the covered area will differ slightly, we approximate the area of this strategy as the WFI field of view (FOV), $0.281 \, \text{deg}^2$ $\sim 1/4 \, \text{deg}^2$.

To determine the limiting $\lya$ flux, the authors of \cite{Wold24} simulated foreground objects in the COSMOS field using HST imaging and populated the field with simulated LAEs including morphologies and spectra, and calculated the recovery fractions as a function of line flux. Using the aforementioned survey strategy, the authors found a 50\% limiting flux of $8.2 \times 10^{-18} \, \text{erg} \, \text{s}^{-1} \, \text{cm}^{-2}$. Based on this limit, in this work we consider several survey strategies using this same observing procedure but with different areas and exposure times. To approximate the limiting flux values of our surveys, we make the common assumption that the survey depth is proportional to the square root of the total exposure time, $f_{\rm lim} \propto t_{\rm exp}^{-1/2}$. The authors of \cite{Wold24} considered two other survey strategies with different exposure times and numbers of pointings and found that they are consistent with this scaling, lending credence to this approximation for this case.

\begin{table*}
    \centering
    \small
    \begin{tabular}{ccccc|ccc}
        \toprule
        Area & Exposure & Depth & $\log_{10} L_{\alpha, \rm lim}$ & Time/pointing & $x_{\mathrm{HI}}$ & $N_{\mathrm{LAEs}}$ & $N_{\mathrm{LAEs}}^{\rm alt}$ \\
        {$[\sim\mathrm{deg}^2]$} & {[$\sim$days]} & {[erg s$^{-1}$ cm$^{-2}$]} & {[erg s$^{-1}$]} & {[h]} & {} & {} & {} \\
        \midrule

        \multirow{6}{*}{$1/4$}
        & \multirow{3}{*}{10}
        & \multirow{3}{*}{$4.38\times 10^{-18}$}
        & \multirow{3}{*}{42.44}
        & \multirow{3}{*}{242.9}
        & 0.30 & 128 & 40 \\
        & & & & & 0.50 & 50 & 20 \\
        & & & & & 0.65 & 13 & 7 \\
        \cmidrule(lr){2-8}

        & \multirow{3}{*}{30}
        & \multirow{3}{*}{$2.53\times 10^{-18}$}
        & \multirow{3}{*}{42.21}
        & \multirow{3}{*}{729.2}
        & 0.30 & 407 & 124 \\
        & & & & & 0.50 & 170 & 63\\
        & & & & & 0.65 & 49 & 24 \\

        \midrule

        \multirow{6}{*}{$1$}
        & \multirow{3}{*}{10}
        & \multirow{3}{*}{$8.76\times 10^{-18}$}
        & \multirow{3}{*}{42.75}
        & \multirow{3}{*}{60.72}
        & 0.30 & 95 & 27 \\
        & & & & & 0.50 & 36 & 12 \\
        & & & & & 0.65 & 8 & 4 \\
        \cmidrule(lr){2-8}

        & \multirow{3}{*}{30}
        & \multirow{3}{*}{$5.06\times 10^{-18}$}
        & \multirow{3}{*}{42.51}
        & \multirow{3}{*}{182.3}
        & 0.30 & 374 & 102 \\
        & & & & & 0.50 & 152 & 50 \\
        & & & & & 0.65 & 42 & 18 \\

        \midrule

        \multirow{6}{*}{$4$}
        & \multirow{3}{*}{10}
        & \multirow{3}{*}{$1.64\times 10^{-17}$}
        & \multirow{3}{*}{43.02}
        & \multirow{3}{*}{17.35}
        & 0.30 & 73 & 19 \\
        & & & & & 0.50 & 26 & 8 \\
        & & & & & 0.65 & 5 & 2 \\
        \cmidrule(lr){2-8}

        & \multirow{3}{*}{30}
        & \multirow{3}{*}{$9.47\times 10^{-18}$}
        & \multirow{3}{*}{42.78}
        & \multirow{3}{*}{52.08}
        & 0.30 & 357 & 89\\
        & & & & & 0.50 & 141 & 41 \\
        & & & & & 0.65 & 36 & 14 \\

        \bottomrule
    \end{tabular}
    \caption{\textbf{Survey properties and normalized LAE counts for the considered survey areas and exposure times.} $L_{\alpha, \rm lim}$ is the limiting (IGM-attenuated) $\lya$ luminosity at $z=7.2$, and each pointing reported in the Time/pointing column consists of 25 position angles with an area of $\sim 1/4 \, \text{deg}^2$. $N_{\rm LAEs}$ represents the normalized number of LAEs for each slice of width 120 cMpc ($\Delta z \sim 0.4$; see section \ref{ss:mock_obs} for details), and $N_{\rm LAEs}^{\rm alt}$ shows the number density using our alternative normalization, which assuming the same normalization as in the our SILVERRUSH analysis (see section \ref{ss:mock_obs} for details). We show LAE number densities for each survey in Figure \ref{fig:n_density}.}
    \label{tab:surveys}
\end{table*}

Our survey strategies are summarized in Table \ref{tab:surveys}. We consider a grid of strategies with total exposure times of $\sim 10$ and $\sim 30$ days and total areas $\sim 1/4$, $\sim 1$, and $\sim 4 \, \text{deg}^2$ (with exact exposure times of 10.12 and 30.38 days, and areas of 0.27, 0.93, and 3.76 deg$^2$ or side lengths of 81, 150, and 300 cMpc). In all cases, we compute the total exposure time as the time per pointing multiplied by the number of required pointings to achieve the desired area, rounded up to the nearest integer. We do not consider overhead time in our hypothetical surveys and report exposure time only.

\begin{figure}
    \centering
    \includegraphics[width=1.\linewidth]{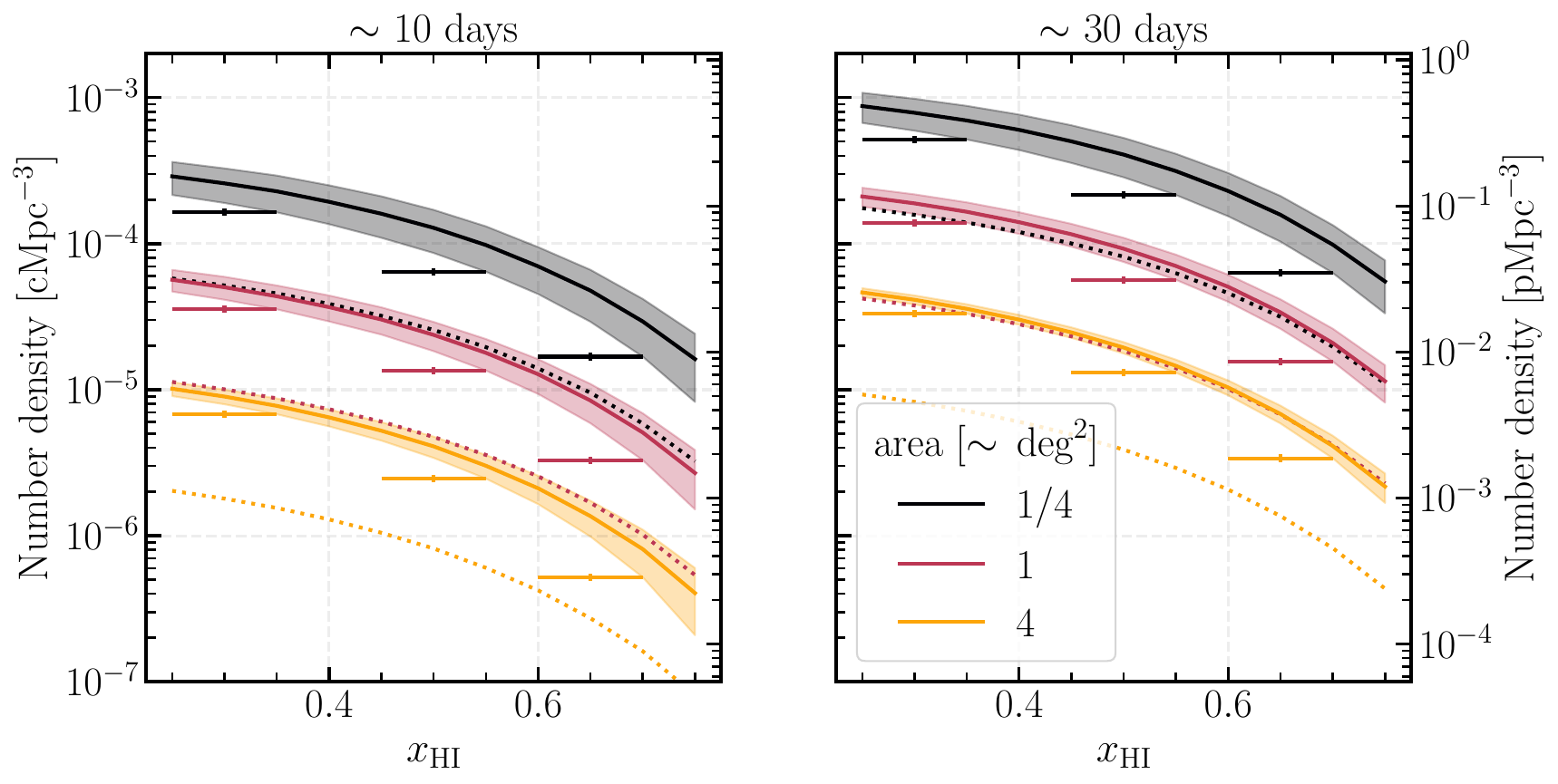}
    \caption{\textbf{LAE number densities predicted by our forward models.} From top to bottom, solid curves show the average volume number density of LAEs above the limiting fluxes in the $\sim1/4$, 1, and 4~deg$^2$ surveys for $\sim$10 (left panel) and 30 day exposure times (right panel; see Table \ref{tab:surveys} for survey details). Shaded regions represent $1 \sigma$ uncertainties on the number densities, accounting for cosmic variance due to the survey area in each case. Horizontal lines show the normalized number densities that we use for each of the three $x_{\rm HI}$ values considered in our Fisher analysis. Dotted curves show the results for our alternative normalization scheme. Left vertical axes show the density in cMpc$^{-3}$, and right axes show the density in pMpc$^{-3}$.}
    \label{fig:n_density}
\end{figure}

\subsection{Mock Observations}\label{ss:mock_obs}

Ideally, one could measure and fit a summary statistic across the entire redshift range available to Roman. However, such a strategy will be highly sensitive to the choice of astrophysical parameters in our model. To avoid this, and to render the summary statistic more sensitive to $x_{\rm HI}$ than to the particular choice of astrophysics in our model, we restrict ourselves to measuring the average clustering across relatively narrow redshift ranges. In any case, the benefits of such a strategy involving redshift evolution are not guaranteed; if the number density of LAEs is too low, the limited number of data at each redshift could cause large uncertainties in the measured statistic. In such a case, averaging the statistic across a wider redshift slice could result in tighter constraints. 

Throughout this work, we focus on constraints that are possible at the low-redshift limit of the WFI grism, $z\sim7.2$. We select slices from our simulations with widths of 120 cMpc, or $\Delta z \sim 0.4$ at $z=7.2$ at fixed values of the average global neutral fraction $x_{\rm HI}$ (we consider thinner slices in Section \ref{ss:z_slices}). We then uniformly select all LAEs with (IGM-attenuated) line fluxes above the flux limit.
In Figure \ref{fig:n_density} we show the average number density of LAEs recovered per 120 cMpc ($\Delta z \sim 0.4$) slice as a function of $x_{\rm HI}$ in our simulations. 

To further ensure that our results are representative of the sensitivity of the statistics to $x_{\rm HI}$ and not the choice of astrophysics in our model, we normalize each slice to have the same number density of LAEs. Rather than set the number density constant across all $x_{\rm HI}$ values, we consider three possible values for $x_{\rm HI}$ at $z=7.2$: $x_{\rm HI} = 0.30, 0.50$, and $0.65$. For each case, we take slices of our lightcones at the desired $x_{\rm HI}$ and those at $\pm 0.05$ (to compute derivatives of our summary statistics for the Fisher analysis; see Section \ref{ss:fisher}). For each set of three $x_{\rm HI}$ values, we adopt a target number density equal to the $-1\sigma$ value of the LAE number density distribution at the highest $x_{\rm HI}$ in each set (i.e., its mean number density minus one standard deviation). We then randomly undersample the LAEs in each slice to achieve the desired number of LAEs $N_{\rm LAEs}$. Those slices which have fewer than $N_{\rm LAEs}$ are rejected. To minimize the effect of the stochastic choice of randomly sampling LAEs, we repeat this procedure 50,000 times. When selecting regions for the surveys with areas smaller than our lightcones, we also randomly select the location of the sub-slice each time. The number of LAEs for each observation and $x_{\rm HI}$ group is summarized in Table \ref{tab:surveys} and visualized in Figure \ref{fig:n_density}. 

This normalization scheme can be interpreted as including the LAE duty cycle as a free parameter with a uniform prior in our $\lya$ emission model; assuming that the duty cycle is uniform across all LAEs, we adjust the fraction of galaxies emitting strongly in $\lya$ in each mock observation in order to match a desired number density (which in a real inference would be the observed number density). Our choice of number density based on the distribution of LAE number counts in each case can be thought of as a prior on the local overdensity of the observation. As we choose a value of $-1\sigma$, our results should hold for the majority of observations. 

When performing our SILVERRUSH analysis, we used a similar normalization procedure. At $z=6.6$ in the SILVERRUSH sample, 321 LAEs were selected uniformly across the $\sim 24 \,\text{deg}^2$ survey area with a 50\% completeness limit of $\log_{10}[L_{\rm lim}/\text{erg s}^{-1}] = 42.8$, amounting to a normalization of 53 LAEs per (42 cMpc--thick) slice of our simulation. When selecting LAEs uniformly above this luminosity limit from our simulations at $x_{\rm HI} = 0.2$ (the mean value at this redshift reported by \cite{Umeda25}), we recover about five times this number of LAEs. To account for the possibility that our forward modeling procedure over predicts the number of LAEs, we include an alternative normalization where we match the number density to $0.20 \times$ the average number density at each central $x_{\rm HI}$ value. We report these numbers in Table \ref{tab:surveys} and number densities in Figure \ref{fig:n_density} as well. 

\subsection{Fisher Information}\label{ss:fisher}

To compare survey strategies and summary statistics quantitatively, we perform a Fisher analysis. If $\boldsymbol{s}$ is the 1-dimensional data vector of our summary statistic (i.e., the value of the Betti-0 curve at all scale bins for one mock observation), then, assuming that the distribution of $\boldsymbol{s}$ is approximately multivariate normal across all realizations, the Fisher information is given by
\begin{equation}\label{eq:fisher}
    F = \frac{\partial \boldsymbol{\mu}^T }{\partial x_{\rm HI}} \boldsymbol{\Sigma}^{-1} \frac{\partial \boldsymbol{\mu}}{\partial x_{\rm HI}},
\end{equation}
where we compute the mean and covariance of $\boldsymbol{s}$ across $N=50,000$ random samples using the maximum likelihood estimator:
\begin{align}
    \boldsymbol{\mu}(x_{\rm HI}) &= \frac{1}{N}\sum_{i=1}^N \boldsymbol{s}(x_{\rm HI}) \\
    \boldsymbol{\Sigma}(x_{\rm HI}) &= \frac{1}{N}\sum_{i=1}^N (\boldsymbol{s}_i(x_{\rm HI}) - \boldsymbol{\mu}(x_{\rm HI}))(\boldsymbol{s}_i(x_{\rm HI}) - \boldsymbol{\mu}(x_{\rm HI}))^T,
\end{align}
and we correct for the inherent bias when computing the inverse covariance using the maximum likelihood estimator with the Hartlap correction \cite{Hartlap07}:
\begin{eqnarray}
    \boldsymbol{\Sigma}^{-1} \rightarrow H \boldsymbol{\Sigma}^{-1} \\
    H = \frac{N_H-D-2}{N_H-1},
\end{eqnarray}
where $N_H$ is the number of independent samples and $D$ is the length of our data array $\boldsymbol{s}$ (i.e., the number of bins). Our random sampling normalization (Section \ref{ss:mock_obs}) means that we reject up to $\sim 16\%$ of our simulation slices (though fewer at lower $x_{\rm HI}$ values), so we adopt a conservative value of $N_H = 2000 \times 0.84 = 1680$. We use $D=9$ (see below), and so the Hartlap correction is negligible, $H \sim 0.994$.

When computing the Fisher information, we consider each of the three separately-normalized $x_{\rm HI}$ groups in isolation (with central values of $x_{\rm HI} = 0.30, 0.50,$ and 0.65). In each case we consider three slices separated in global neutral fractions by $\Delta x_{\rm HI} = 0.05$ and compute the derivative of $\boldsymbol{\mu}$ at $x_{\rm HI}$ using the central finite difference:

\begin{equation}
    \frac{\partial\boldsymbol{\mu}}{\partial x_{\mathrm{HI}}}
\bigg|_{x_{\mathrm{HI}}} = \frac{\boldsymbol{\mu}(x_{\rm HI}+0.05) - \boldsymbol{\mu}(x_{\rm HI}-0.05)}{0.10}.
\end{equation}
With the Fisher information in hand, we compute the minimum achievable uncertainty on $x_{\rm HI}$ using the Cram\'er-Rao bound \citep{Rao1992, Cramer1999}: $\sigma_{\rm min} = 1/\sqrt{F}$.

We compute each summary statistic within 9 linearly-spaced bins in scale. The minimum scale is set by the resolution of our simulations (1.5 cMpc), but the maximum scale must be chosen in each case depending on the number density of LAEs. A desirable maximum scale is one in which all statistics have had the opportunity to approximately asymptote to their large-scale values without including scales so large such that the value of the statistic at those scales is the same across all lightcones (resulting in a singular covariance matrix). For the purposes of this work, we find that twice the characteristic LAE spacing ($2n^{-1/d}$, where $n$ is the volume or surface number density and $d$ is the dimensionality of the observation, i.e., $d=3$ or 2) provides a reasonable maximum scale in all cases. 

\subsubsection{Fractional Fisher information by linking length}\label{ss:frac_fish}

It will be useful to compute the fraction of the total information that each bin contributes; see \citetalias{Wyatt26_PH} for more detail, but we describe the process briefly here. We express the Fisher information as a sum of contributions of each of the eigenmodes $i$ of the covariance matrix of the data vectors, in terms of the eigenvalues $\lambda_i$ and eigenvectors $\boldsymbol{v_i}$:
\begin{equation}\label{eq:fisher_decomposed}
    F = \sum_i \frac{(\boldsymbol{v}_i^T \boldsymbol{\mu}')^2}{\lambda_i}.
\end{equation}
Then, if $(v_i)_j$ is the component of the $i$-th eigenvector in the direction of the physical scale bin $j$, the information that a scale $j$ contributes to the total information is given by the sum Eq. \ref{eq:fisher_decomposed} with an additional weighting by $(v_i)_j$:
\begin{equation}\label{eq:fisher-scale}
    \tilde{F}^{\rm scale}_j = \sum_i \frac{(\boldsymbol{v}_i^T \boldsymbol{\mu}')^2}{\lambda_i} (v_i)_j^2.
\end{equation}
This leaves us with a normalized fractional contribution of each bin $j$ to the total information, so that $F^{-1}\sum_j \tilde{F}_j^{\rm scale} = 1$.

\section{Results}\label{s:results}

\subsection{Comparison of observing strategies}\label{ss:compare_obs}

\begin{figure}
    \centering
    \includegraphics[width=1.\linewidth]{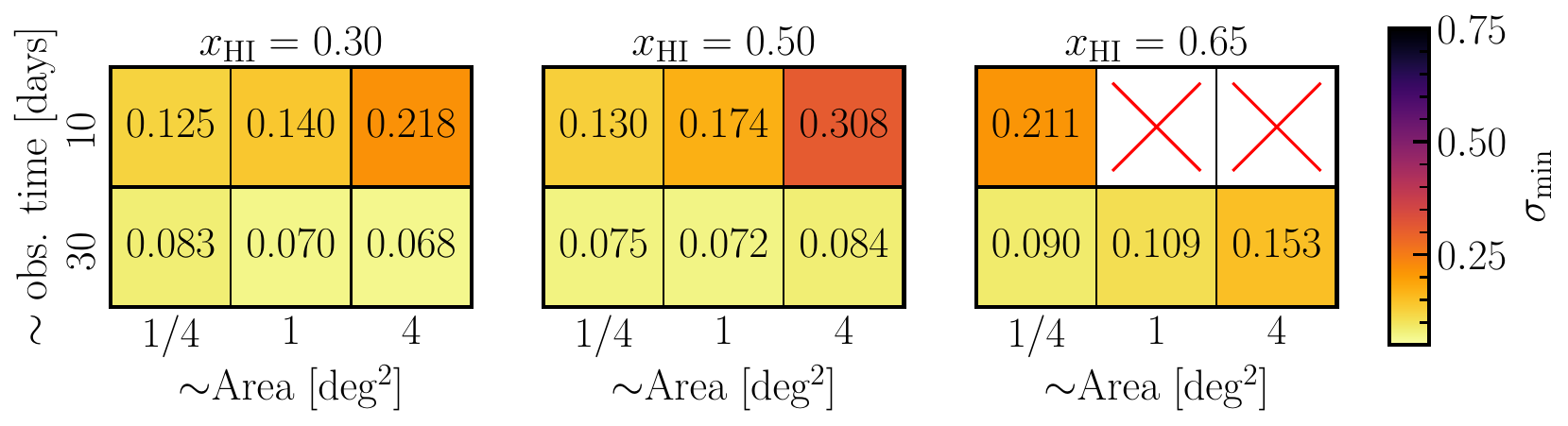}
    \caption{\textbf{Roman is capable of informative constraints on $x_{\rm HI}$ using the 3-dimensional clustering of LAEs.} Panels show results for the minimum uncertainty on the global neutral fraction $\sigma_{\rm min} = 1/\sqrt{F}$ using the Betti-0 curve at $z=7.2$ for global neutral fractions of $x_{\rm HI} = 0.30, 0.50,$ and 0.65 for $\sim$10 and 30 day exposure times at areas of $\sim 1/4, 1,$ and 4 deg$^2$. Red Xs mark observations with fewer than 10 LAEs total (in such observations the Fisher information yields large uncertainties on $x_{\rm HI}$). For 10 day observations, areas as small as a single pointing provide substantially better constraints on $x_{\rm HI}$, despite the increased uncertainty from cosmic variance. For 30 day observations, this is true only at $x_{\rm HI} \gtrsim 0.50$.}
    \label{fig:sig_min}
\end{figure}

As we consider observations at fixed exposure times, the achievable uncertainties depend on a balance between depth and area; higher depth and smaller area surveys result in a larger number density of LAEs, but also increased uncertainty due to cosmic variance. Figure \ref{fig:sig_min} shows the minimum uncertainty on $x_{\rm HI}$ for all observing strategies considered in this work using the Betti-0 curve (we compare other summary statistics in Section \ref{ss:summaries}, but find that the Betti-0 curve provides the best constraints). If the number of observed LAEs is too small, the clustering cannot be properly characterized. Therefore, in cases where our normalization scheme results in $N_{\rm LAEs} < 10$, we do not report $\sigma_{\rm min}$ values, though we note that our particular choice of cutoff is somewhat arbitrary. In any case, in such observations the Fisher information yields large uncertainties on $x_{\rm HI}$, in some cases extending beyond the physically allowed range [0,1].

Our results indicate that constraints on $x_{\rm HI}$ to within $\lesssim 20\%$ (in absolute terms) are possible using Roman with exposure times of $ 10$ days, while 30 day exposures can constrain $x_{\rm HI}$ to within $\lesssim 10\%$. In general, we find that, due to the scarcity of visible LAEs at higher $x_{\rm HI}$ values, smaller area surveys provide better constraints, despite the increase in cosmic variance (recall that the smallest area considered here, $\sim 1/4$ deg, is approximately the FOV of the WFI). For $\sim 10$ day exposure times, this is true across all $x_{\rm HI}$ values considered, $x_{\rm HI} \geq 0.30$. 30 day exposures recover a high enough number density at $x_{\rm HI} \lesssim 0.50$ for wider area surveys to gain a slight advantage, with the ideal area depending on the exact value of $x_{\rm HI}$, though at higher global neutral fractions smaller areas still provide significantly smaller constraints. 

\subsection{Alternative normalization}

\begin{figure}
    \centering
    \includegraphics[width=1.\linewidth]{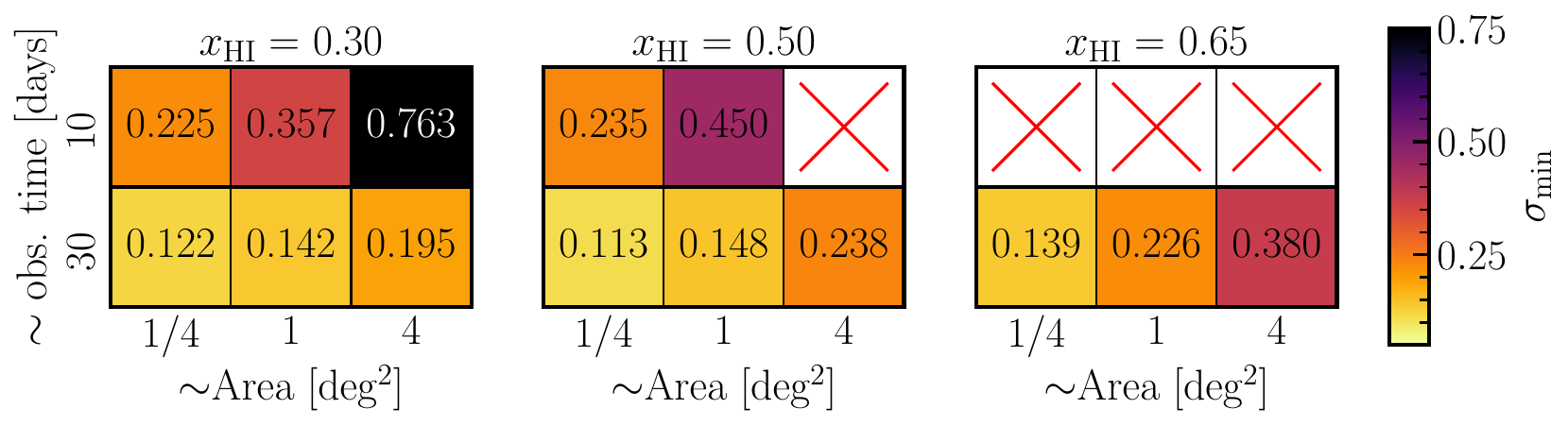}
    \caption{\textbf{The same as Figure \ref{fig:sig_min}, but with our alternative normalization scheme to match that applied to the SILVERRUSH analysis in our previous work.} Red Xs mark observations with fewer than 10 LAEs total (in such observations the Fisher information yields large uncertainties on $x_{\rm HI}$). With this alternative normalization, the number densities are considerably smaller, and so constraints become worse. Lower number densities amplify the benefits of smaller area, deeper surveys, and in these `pessimistic' cases, 30 day exposures can still constrain $x_{\rm HI}$ to $\lesssim 15\%$, while 10 day exposures only provide meaningful constraints if reionization is more than halfway complete, $x_{\rm HI} < 0.50$.  }
    \label{fig:sig_min_quart}
\end{figure}

Here we explore the effect of our alternative normalization scheme (see Section \ref{ss:mock_obs}) on the results. In this case, the number density of LAEs is about 1/4--1/2 that of our fiducial cases, and so constraints become worse. We show results in Figure \ref{fig:sig_min_quart}. As expected, $\sigma_{\rm min}$ is larger in each case, and the smaller number densities amplify the benefits of a smaller area, deeper survey, even when accounting for cosmic variance. As in Figure \ref{fig:sig_min}, we do not report $\sigma_{\rm min}$ values in cases with $N_{\rm LAEs} < 10$. In these `pessimistic' cases, 30 day exposures can still constrain $x_{\rm HI}$ to within $\lesssim 15\%$ (in absolute terms), while 10 day exposures only provide meaningful constraints if reionization is more than halfway complete, i.e., $x_{\rm HI} < 0.50$. 

\subsection{Comparison of summary statistics}\label{ss:summaries}

\begin{figure}
    \centering
    \includegraphics[width=0.85\linewidth]{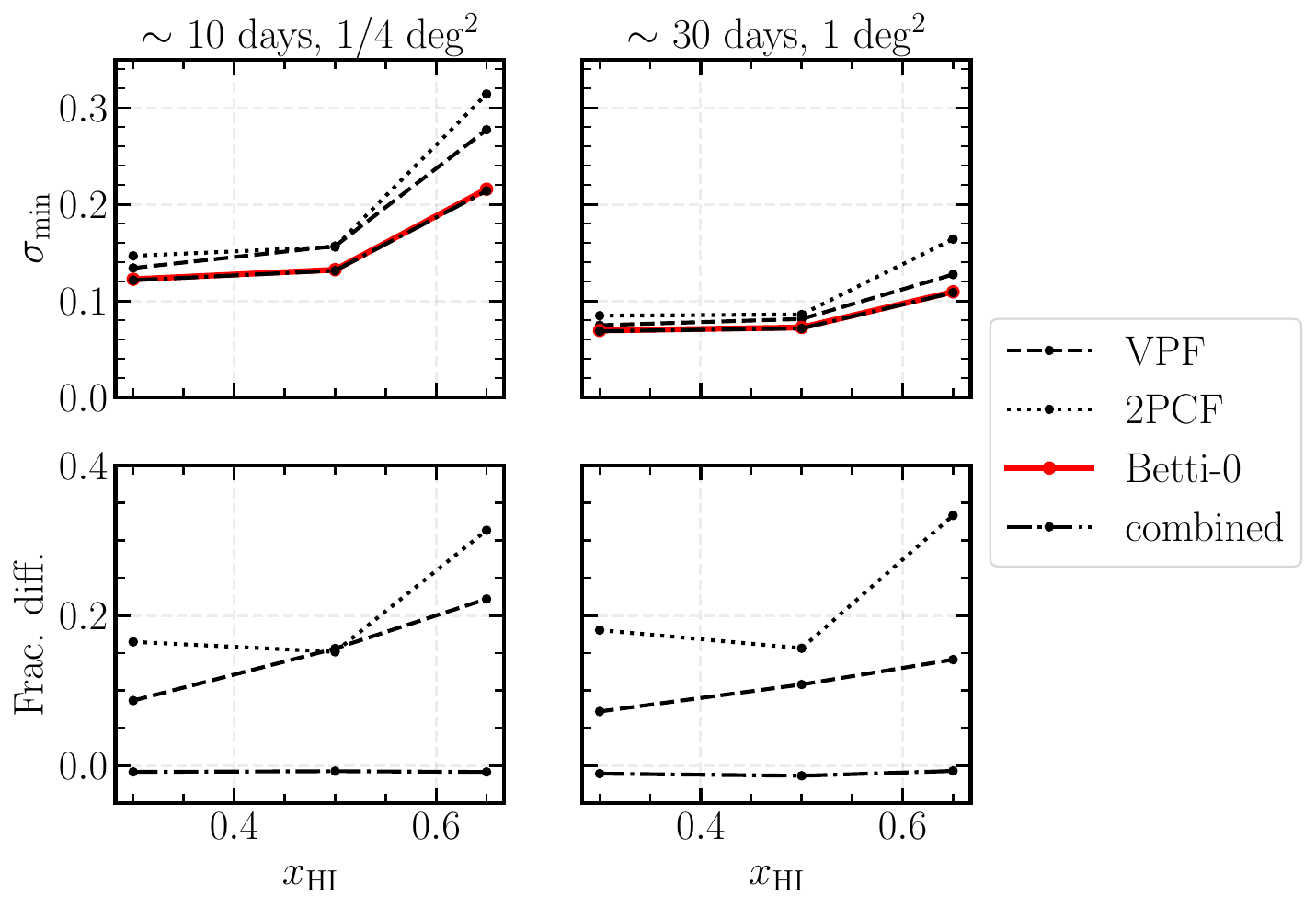}
    \caption{\textbf{The Betti-0 curve provides constraints that are up to $\sim 20$-$30\%$ smaller (in relative terms) than the the void probability function or 2 point correlation function in LAE surveys possible with Roman.} Top panels show the minimum achievable uncertainty $\sigma_{\rm min}$ using the Betti-0 curve, VPF, 2PCF, and a simultaneous constraint of all three statistics as a function of $x_{\rm HI}$ in our fiducial observational strategies. Bottom panels show the fractional difference in $\sigma_{\rm min}$ for each statistic and the Betti-0 curve, $-(\sigma_{\rm min}^{\beta_0} - \sigma_{\rm min})/\sigma_{\rm min}$.}
    \label{fig:all_stats}
\end{figure}

We compare the performance of the Betti-0 curve against the two-point correlation function and void probability function in Figure \ref{fig:all_stats}. For this comparison and those that follow, we use our fiducial normalization scheme, and choose a representative survey area for each exposure time --- we compare results for the $\sim 10$ day, $\sim 1/4$ deg$^2$ area survey and the $\sim 30$ day, $\sim 1$ deg$^2$ survey, which provide the best constraints across all $x_{\rm HI}$ values considered for each exposure time. It is worth noting that these two configurations also happen to have similar depths and number densities (see Table \ref{tab:surveys} and Figure \ref{fig:n_density}).

The top panels of Figure \ref{fig:all_stats} show the minimum uncertainties achievable by each statistic, as well as that achievable by fitting all three statistics simultaneously. The bottom panels show the fractional difference in $\sigma_{\rm min}$ for each statistic compared with the Betti-0 curve, $-(\sigma_{\rm min}^{\beta_0} - \sigma_{\rm min})/\sigma_{\rm min}$. The Betti-0 curve outperforms both other statistics, providing constraints which are up to $\sim 20$-30\% smaller (in relative terms), depending on the statistic and $x_{\rm HI}$. See Appendix \ref{A:conv} for discussion of convergence.

\subsection{Redshift uncertainties}

\begin{figure}
    \centering
    \includegraphics[width=0.85\linewidth]{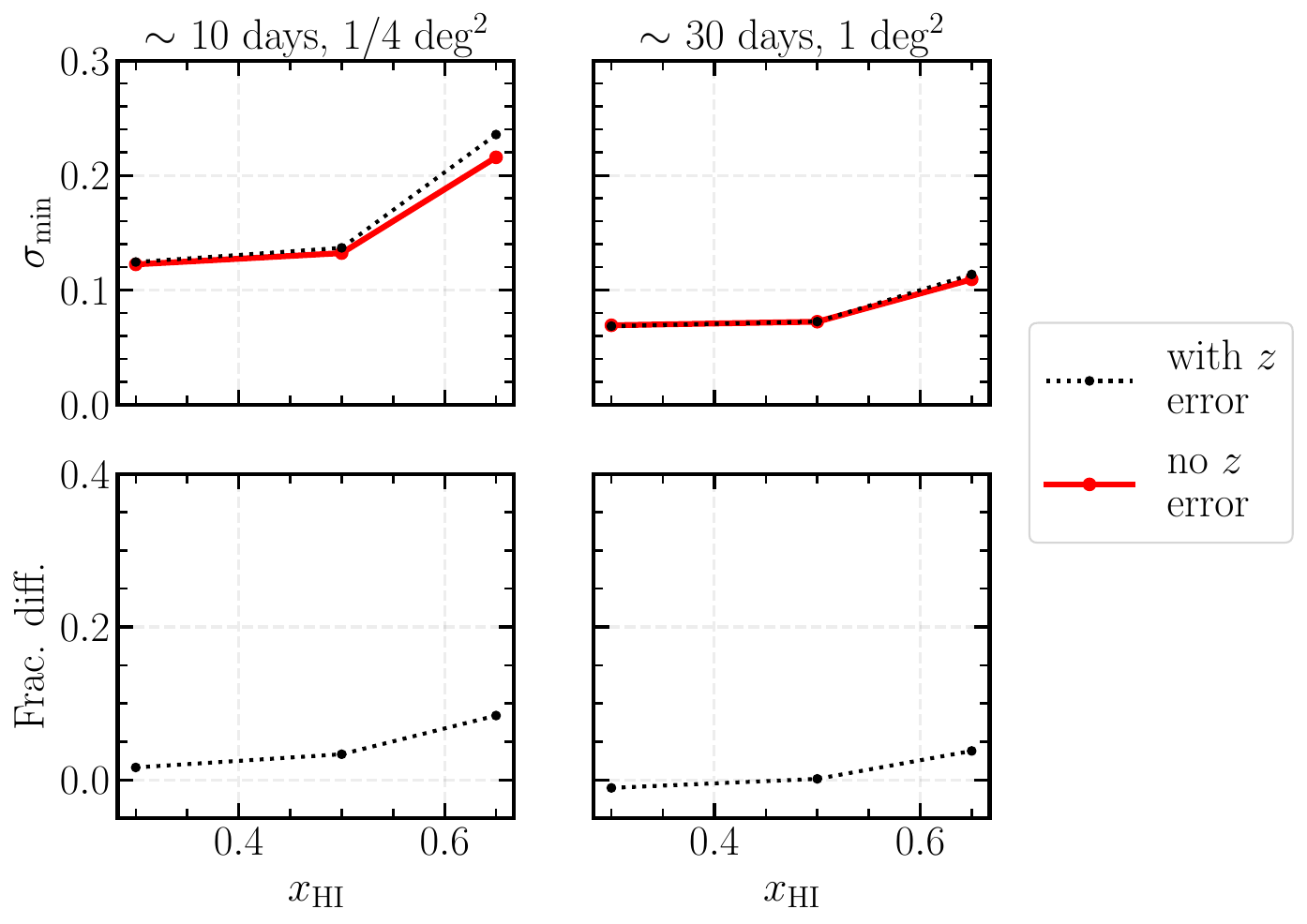}
    \caption{\textbf{Redshift uncertainties due to the spectral resolution of the Roman WFI grism generally have a small effect on constraints of the global neutral fraction using the Betti-0 curve.} Top panels show minimum uncertainties achievable on $x_{\rm HI}$ using the Betti-0 curve in our fiducial observational strategies. Solid red lines show the results without redshift errors, and dotted black lines show results including errors. The bottom panels show the fractional differences between $\sigma_{\rm min}$ with and without redshift errors, $-(\sigma_{\rm min} - \sigma_{\rm min}^{\rm err})/\sigma_{\rm min}^{\rm err}$ which are $\lesssim 10\%$, and in many cases even smaller. Redshift errors cause a more significant reduction in constraining power at larger values of $x_{\rm HI}$ where the number density of LAEs is smaller.}
    \label{fig:z_uncertainty}
\end{figure}

Uncertainties in the redshift values for observed LAEs should cause the information from the 3-dimensional clustering to decrease. Unless ground-based follow-ups are performed, one of the largest sources of redshift uncertainty from observations using Roman's grism will be due to its spectral resolution. The spectral resolution of the WFI grism is $R = \lambda/\text{FWHM} = 460 \lambda/(1 \mu\text{m})$. As a conservative first order estimate, we approximate the redshift uncertainty of LAEs using the spectral resolution, so that the 
$1\sigma$ uncertainty on the measured wavelength is given by $\sigma_\lambda = \text{FWHM}/2.355$, and the $1\sigma$ uncertainty on the recovered redshift is thus $\sigma_z = \sigma_\lambda/\lambda_\alpha$, where $\lambda_\alpha$ is the rest-frame $\lya$ wavelength (in $\mu \text{m}$). At $z=7.2$, this corresponds to $2.6 \, \text{cMpc}$ or just $1.7\,\text{voxels}$ in our simulation. To estimate the effect of this uncertainty on the inference of $x_{\rm HI}$, we repeat our Fisher analysis, but to each LAE's $z$-coordinate we add a Gaussian random variable centered at 0 with $\sigma=\sigma_z$. Because the slices are much thicker than the redshift uncertainty, we ignore the possibility that LAEs outside of the original slice will move into the slice, and vice versa. We show results in Figure \ref{fig:z_uncertainty} and find that the redshift errors generally have a small effect on constraints: uncertainties without redshift errors are $\lesssim 10\%$ smaller (in relative terms) than those including errors, and in many cases the difference is even smaller. Redshift errors cause a more significant reduction in constraining power at larger values of $x_{\rm HI}$ where the number density of LAEs is smaller.

If the redshifts are determined from the $\lya$ emission alone, then there will be an added uncertainty due to the offset of the line from the rest frame of the galaxy. The model that we use to assign $\lya$ emission to galaxies predicts a distribution of velocity offsets with a mean of $\sim 200 \, \text{km}\,\text{s}^{-1}$ and a standard deviation of $\sim 100 \, \text{km}\,\text{s}^{-1}$. Across our relatively narrow redshift slices, a mean velocity offset will result in an approximately constant shift along the $z$-axis, and thus will not affect any clustering characterization. The standard deviation in the velocity offset, however, will shift the positions of LAEs with a standard devaition of $(\sigma_{\rm off}/c)  (1 + 7.2)$, which is less than 1 cMpc for $\sigma_{\rm off} \sim 100 \, \text{km}\,\text{s}^{-1}$. Therefore the added uncertainty in $x_{\rm HI}$ from this effect should be even less than that due to the spectral resolution uncertainty above.

\subsection{Comparison of slice width}\label{ss:z_slices}

\begin{figure}
    \centering
    \includegraphics[width=1.\linewidth]{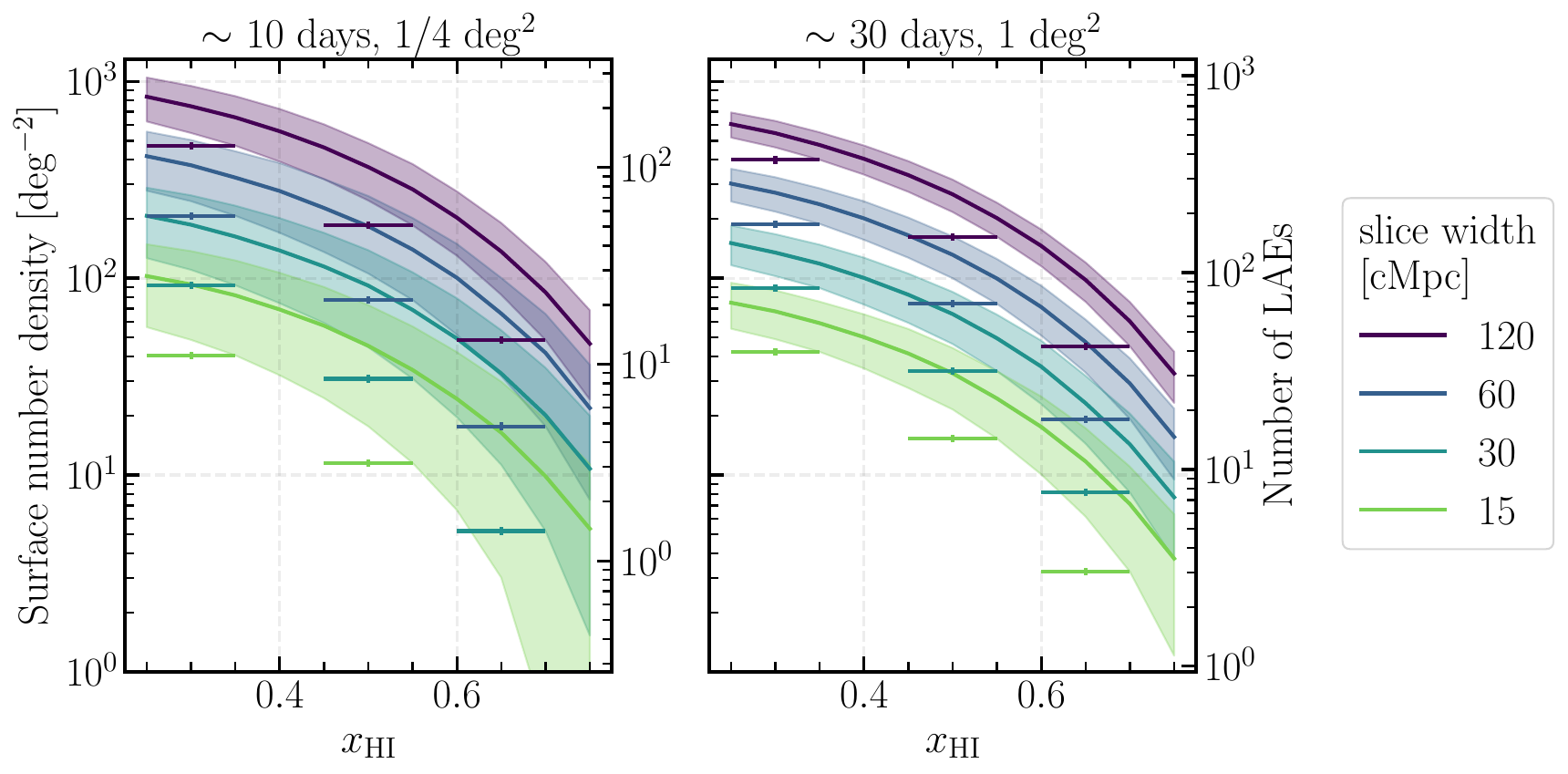}
    \caption{\textbf{A comparison of the surface number density of LAEs in our fiducial survey configurations for various slice widths.} Curves and shaded regions show the average and $1\sigma$ deviations of the surface number densities (left axis label) and numbers (right axis label) of LAEs for each configuration and slice width. Horizontal lines show the normalized number of LAEs for our Fisher analysis for each $x_{\rm HI}$ group. The number density is proportional to the width, as expected.
    }
    \label{fig:surface_dens}
\end{figure}

\begin{figure}
    \centering
    \includegraphics[width=1.\linewidth]{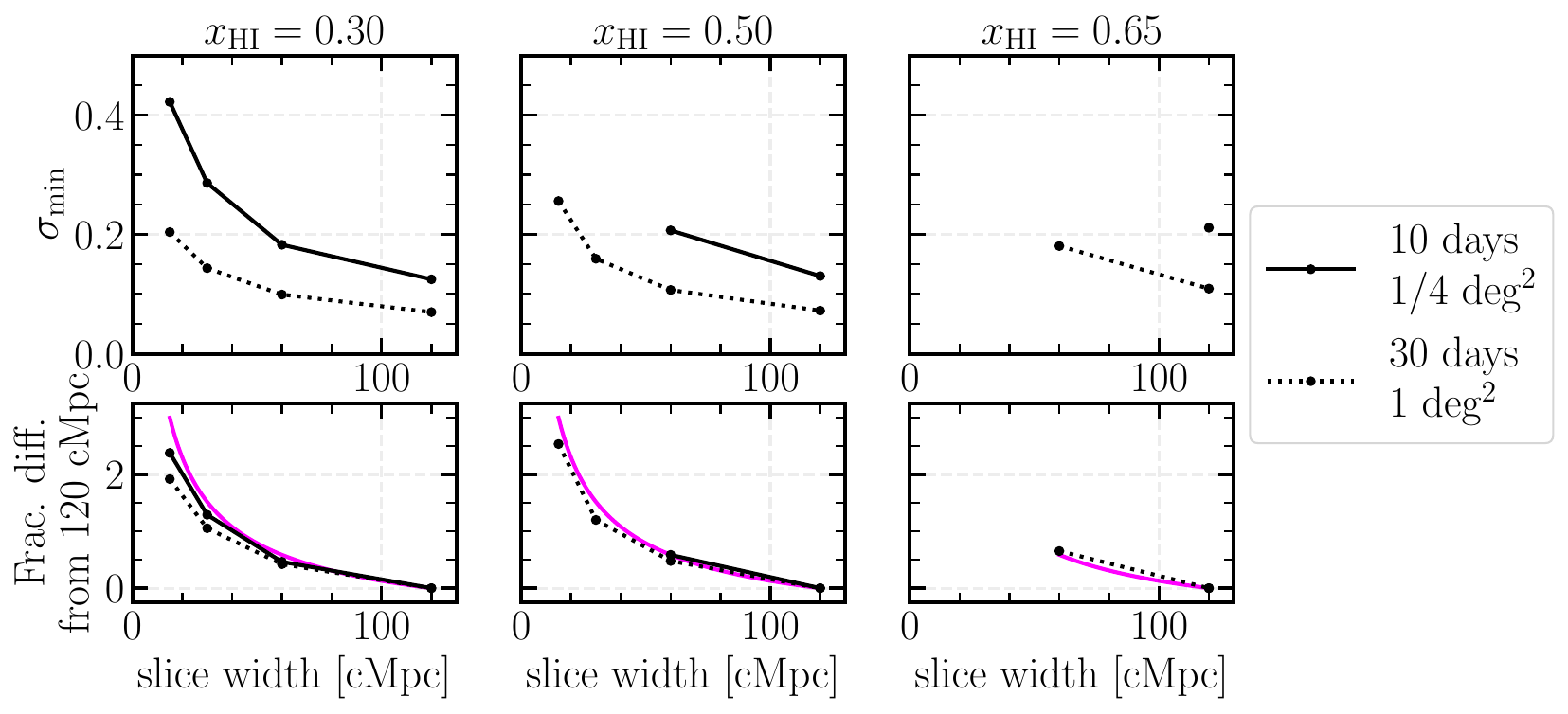}
    \caption{\textbf{30 day exposures can constrain $x_{\rm HI}$ to within $ \lesssim 20\%$ (in absolute terms) with slice widths as small as $\Delta z \sim 0.2$ (60 cMpc), while 10 day exposures require $\Delta z \sim 0.4$ (120 cMpc) for the same constraint at the highest $x_{\rm HI}$ values.} Top panels show $\sigma_{\rm min}$ for both fiducial surveys (line styles) at various values of $x_{\rm HI}$ (columns) as a function of the slice width. Bottom panels show the fractional difference in $\sigma_{\rm min}$ from the value achieved with a 120 cMpc slice. Magenta lines show the fractional change assuming that the minimum uncertainty is a power law with slice width, $\sigma_{\rm min} \propto w^{-2/3}$, which provides a reasonable visual fit to the results. Values are not reported in cases where the LAE number density drops below 10 per slice.}
    \label{fig:slice_width}
\end{figure}

As discussed in Section \ref{ss:mock_obs}, we consider constraints of $x_{\rm HI}$ at a single redshift using LAEs selected within slices of a given width (throughout most of this work we consider a slice width of 120 cMpc or $\Delta z \sim 0.4$). The choice of slice width will affect constraints in two ways; a wider slice reduces uncertainty by increasing the number of sources but also averages over a longer cosmic time interval (and hence more of the reionization process). There is no obvious way to define an ``ideal'' slice width considering these effects, and so we simply report how the constraints change as a function of slice width. To make slices of widths smaller than our fiducial value, we select the sub-slice of the original slice which has the closest $x_{\rm HI}$ value to the desired value.

For reference, in Figure \ref{fig:surface_dens} we show the surface number densities and numbers of LAEs in our two fiducial survey configurations at slice widths of 120, 60, 30, and 15 cMpc ($\Delta z \sim 0.4, 0.2, 0.1,$ and 0.05),\footnote{Exact redshift widths: 0.36, 0.18, 0.09, and 0.04.} though the number densities are proportional to the slice width, as expected. The top panels of Figure \ref{fig:slice_width} show the minimum achievable uncertainty for both fiducial surveys as a function of the slice width. Bottom panels show the fractional change in $\sigma_{\rm min}$ with slice width compared with the value at 120 cMpc, $[\sigma_{\rm min}/\sigma_{\rm min}(w_{120})] - 1$. Magenta lines show the fractional change assuming that the minimum uncertainty is a power law with slice width, $\sigma_{\rm min} \propto w^{-2/3}$, which provides a reasonable visual fit to the results. At high $x_{\rm HI}$ and narrow slice widths, few LAEs are recovered; as in Section \ref{ss:compare_obs}, in cases where the number of LAEs from our normalization scheme is $< 10$, we do not report $\sigma_{\rm min}$ values. With a 30 day exposure, a slice width as small as $\Delta z \sim 0.2$ (60 cMpc) can provide constraints on $x_{\rm HI}$ to within $ \lesssim 20\%$ (in absolute terms), while 10 day exposures require $\Delta z \sim 0.4$ (120 cMpc) for the same constraint at the highest $x_{\rm HI}$ values.

\subsection{2 vs. 3 dimensions}\label{ss:2dvs3d}

\begin{figure}
    \centering
    \includegraphics[width=0.82\linewidth]{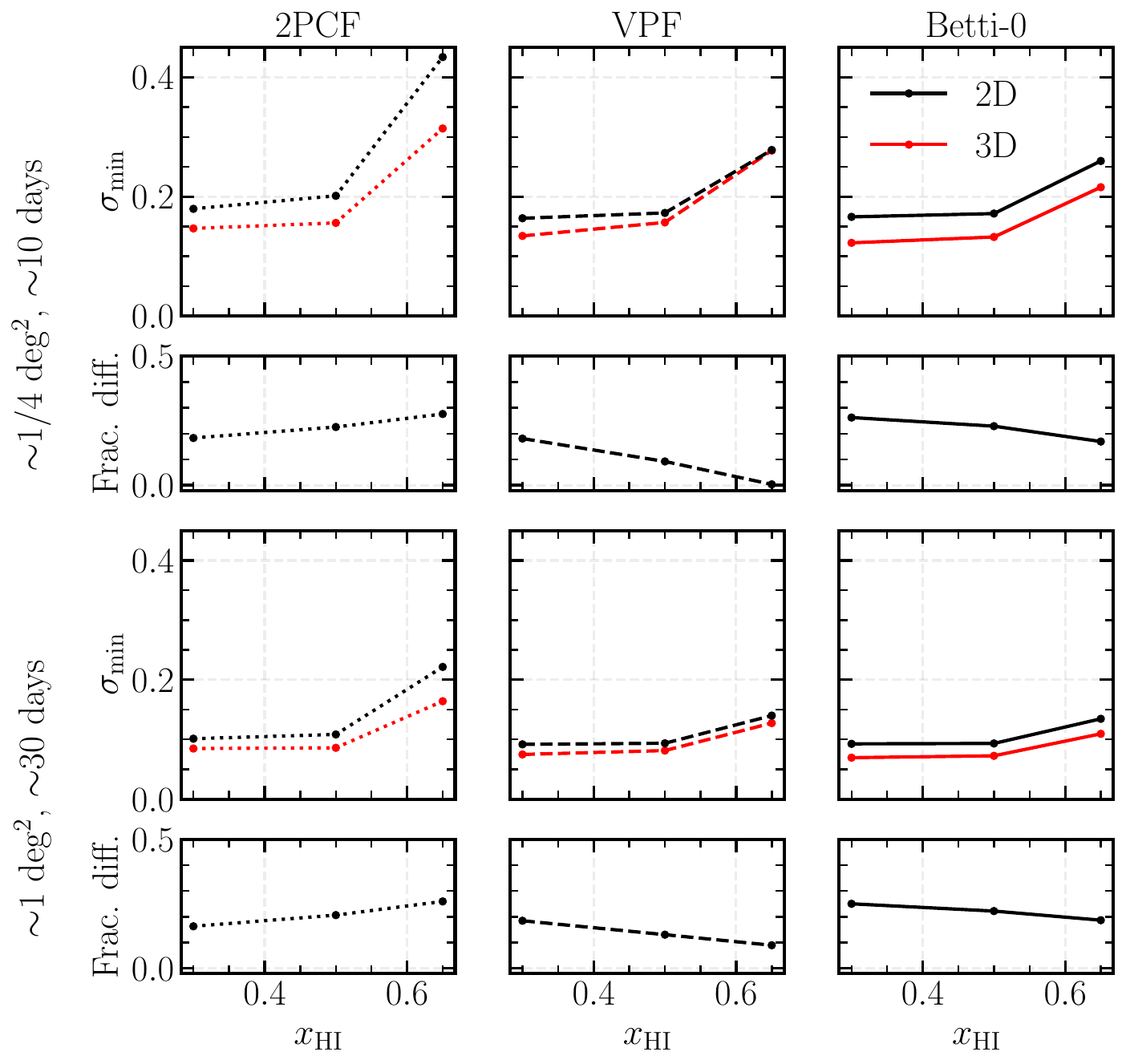}
    \caption{\textbf{Improvements to constraints when considering the full 3-dimensional clustering of LAEs depends on $x_{\rm HI}$ and the choice of summary statistic.} Each pair of rows shows results for our two fiducial observational strategies, and columns show results for each summary statistic. In each pair of rows, top panels show minimum uncertainties achievable on $x_{\rm HI}$. Red lines show the results using the 3-dimensional locations of LAEs, while black lines show results using only their 2-dimensional locations (i.e., in the plane of the sky). Bottom panels show the fractional difference between $\sigma_{\rm min}$ in the 2D and 3D cases, $-(\sigma_{\rm min} - \sigma_{\rm min}^{\rm 2D})/\sigma_{\rm min}^{2D}$.}
    \label{fig:2d_compare}
\end{figure}

In Figure \ref{fig:2d_compare} we compare the additional information gained by using the full 3-dimensional distribution of LAEs in our 120 cMpc slices over using the 2-dimensional locations only. For this comparison, we simply compute each statistic using only the coordinates of each LAE in the plane of the sky (that is, ignoring their $z$-coordinates). Improvements to constraints depend on $x_{\rm HI}$ and the choice of summary statistic. Compared with 2-dimensional clustering, the 3-dimensional 2PCF and Betti-0 curve provide constraints that are $\sim 20\%$ smaller (in relative terms), while the VPF shows a smaller change, and at the largest $x_{\rm HI}$ values, shows very little improvement when using 3-dimensional coordinates. 

\section{Discussion: correspondence between components and ionized bubbles}\label{s:discussion}

The Betti-0 curve counts the number of components formed by grouping together LAEs using the friends-of-friends method as a function of the linking length. In a previous work, we showed that the Betti-0 curve is most sensitive to the global neutral fraction at a particular linking length \citepalias{Wyatt26_PH}. In this work, we explore the physical significance of this scale, and we find that there is a correspondence between the clusters formed at this scale and ionized bubbles. As we show below, we find that such a linking length forms groups which are most similar (compared with any other linking length) to LAEs grouped by their respective ionized bubbles --- that is, when all LAEs within a single ionized bubble are grouped and no LAEs from different bubbles are linked. Our results indicate that the Betti-0 may serve as an effective constraint of the morphology, and motivates further exploration of clustering as a probe of ionized bubble morphology.

\subsection{Intuitive example}

\begin{figure}
    \centering
    \includegraphics[width=1.0\linewidth]{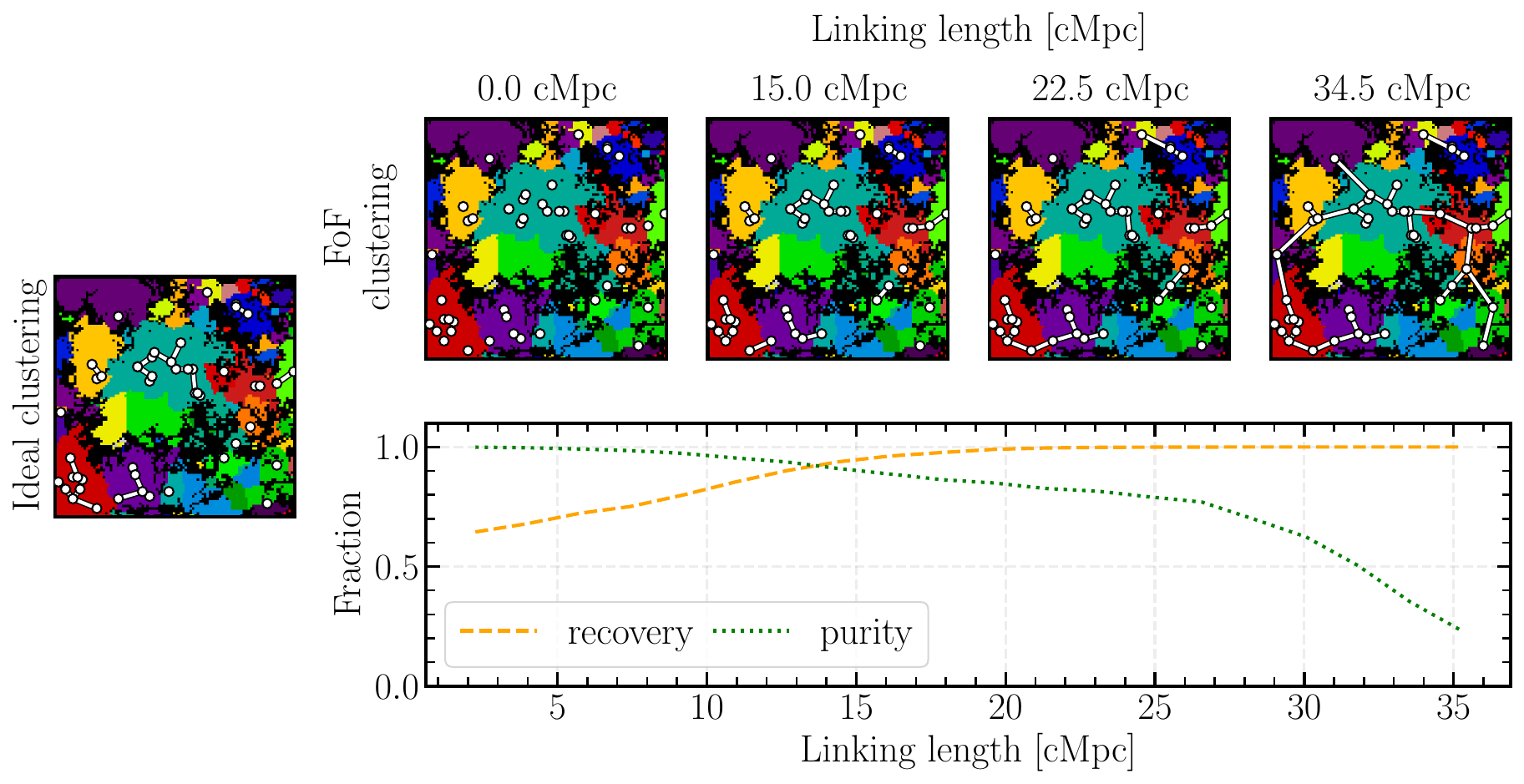}
    \caption{\textbf{The friends-of-friends clustering method is able to achieve a clustering that agrees well with an ideal, per-bubble clustering of LAEs.} Panels show a slice from a mock $\sim 30$ \, \text{day}, $\sim 1 \, \text{deg}^2$ observation at $x_{\rm HI} = 0.30$. Colors denote individual bubbles defined using the watershed method, and observed LAEs are shown as white points. Bubbles are shown in a voxel-wide (1.5 cMpc) slice, while LAEs are shown in a 15 cMpc-wide slice. The left panel shows an ideal clustering where all LAEs are grouped by their respective bubbles, while the right four panels show the clustering achieved using the friends-of-friends method at various linking lengths. In all cases, the links shown are computed using the minimum spanning tree for visual clarity. The bottom right panel shows the cluster recovery and purity fractions as a function of linking length across 100 random undersamples of LAEs in this particular lightcone (see Section \ref{ss:mock_obs}). In this example, a linking length of $\sim 15\,\text{cMpc}$ results in recovery and purity fractions of $\sim 0.90$, meaning that, on average, 90\% of LAEs within a given bubble are in a single cluster, and 90\% of LAEs within each cluster belong to the same bubble.}
    \label{fig:grouping_compare}
\end{figure}

Due to the nature of reionization as a percolation process, the extent of individual ionized bubbles is not well-defined \cite{Furlanetto16, Busch20, Thelie22}. There exist several methods for defining distinct bubbles, and in this work we use the watershed method \cite{Lin16}. In this method, ionized voxels are identified as local ``minima'' based on their Euclidean distance to the nearest neutral voxel $d_i$ (which in our case is defined as voxels with neutral fractions $> 0.5$). A smoothing procedure known as the ``$h$-minimum transform'' is then used to smooth local minima by imposing a contrast limit, which avoids over-segmentation due to spurious minima attributed to noise. Then, contours of constant and increasing $d_i$ are assigned to such minima as distinct bubbles until adjacent bubbles touch. The watershed method requires the specification of the free parameter $h$. As suggested in \cite{Lin16}, we vary $h$ between 0 and 2 voxels, and find that the bubble volume distribution asymptotes in the range $h\sim 0.5-1.0$, and so we choose a value of $h = 0.75$ for this work. We use \texttt{scikit-image} to compute the watershed segmentation \cite{scikit-image}.

In Figure \ref{fig:grouping_compare} we compare an ``ideal'' grouping of LAEs to the clustering defined by the friends-of-friends method across several scales. We define the ideal clustering as one in which all LAEs within a given bubble are grouped together, and no LAEs from distinct bubbles are linked. For this example we consider the $\sim 30$ \, \text{day}, $\sim 1 \, \text{deg}^2$ survey at $x_{\rm HI} = 0.30$, so each slice is 150 cMpc on a side. Bubbles are shown using a single voxel--wide slice (1.5 cMpc), where colors denote distinct bubbles from the watershed method. LAEs are shown in a slice of width 10 voxels (15 cMpc). The links shown are computed using the minimum spanning tree (MST). We choose to use the MST as it reduces the number of links for the sake of visual clarity --- it results in identical groups to friends-of-friends, and does not otherwise affect our results. To determine the links for the per-bubble grouping, the MST is computed on all LAEs within each bubble individually. In all cases, the grouping is considered in 3 dimensions and computed on the entire mock observation, not just the slice shown. 

As the linking length is increased, there is a balance between two effects. At small scales, LAEs within individual bubbles are linked together, though in most cases such groups are fragmented within a given bubble --- that is, not all LAEs within a single bubble belong to a single cluster. As the linking length increases further, all LAEs within a given bubble begin to be grouped together, but links also begin to form between LAEs in distinct bubbles. Eventually, at a sufficiently large scale, all LAEs become grouped. At some intermediate linking length, the clusters formed by friends-of-friends will be most similar to the per-bubble grouping, compared with any other linking length. To gain a more quantitative understanding of this process, we compute two values:
\begin{enumerate}[(i)]
    \item For a given bubble, we define the \textit{cluster recovery fraction} as the fraction of LAEs within that bubble belonging to the single friends-of-friends group containing the largest number of LAEs from the bubble. In Figure \ref{fig:grouping_compare}, we show the average of this fraction across all bubbles. Following the qualitative description above, at small scales this fraction is low, as clusters of LAEs within bubbles are fragmented. As the linking length increases, so does the recovery fraction, though at sufficiently large scales the fraction is guaranteed to be unity, as all LAEs become grouped; at such scales, while all LAEs within bubbles are indeed grouped into a single cluster, the cluster also contains LAEs from other bubbles, and so the recovery fraction becomes less meaningful on its own. 
    \item As such, it is also useful to simultaneously consider the \textit{cluster purity fraction}. For a given friends-of-friends cluster, we identify the bubble which contributes the most LAEs to that cluster. The cluster purity fraction is then the fraction of LAEs in this friends-of-friends cluster which belong to that bubble. In Figure \ref{fig:grouping_compare}, we show the average of this fraction across all friends-of-friends clusters. At large scales, this value decreases as more LAEs are added to clusters outside of their own bubble. In contrast to the recovery fraction, at small scales the purity approaches unity; at small linking lengths, while clusters are unlikely to contain LAEs from different bubbles, the clusters are also unlikely to constain all LAEs within a single bubble and so the fraction becomes less meaningful on its own.
\end{enumerate}
Figure \ref{fig:grouping_compare} shows the expected trends of these two quantities. At intermediate linking lengths, the friends-of-friends clustering is able to achieve a balance where both fractions are large, indicating that it recovers the per-bubble clustering well at these scales. In this example, a linking length of $\sim 15\,\text{cMpc}$ results in recovery and purity fractions of $\sim 0.90$, meaning that, on average, 90\% of LAEs within a given bubble are in a single cluster, and 90\% of LAEs within each cluster belong to the same bubble.

In this section, we have shown that the friends-of-friends clustering is able to achieve, at a particular linking length, a clustering which is very similar to the ideal, per-bubble clustering for a single one of our survey configurations. In the next section, we show that this is true across all of our considered surverys, regardless of number density. We also connect this result to the Betti-0 curve explicitly. As the Betti-0 curve relies on counting the number of components (clusters) formed using the friends-of-friends algorithm, we find that there is a correspondence between this linking length and the length where the Betti-0 curve is maximally informative about the global neutral fraction.

\subsection{Mutual information between friends-of-friends clusters and bubbles}

\begin{figure}
    \centering
    \includegraphics[width=1.\linewidth]{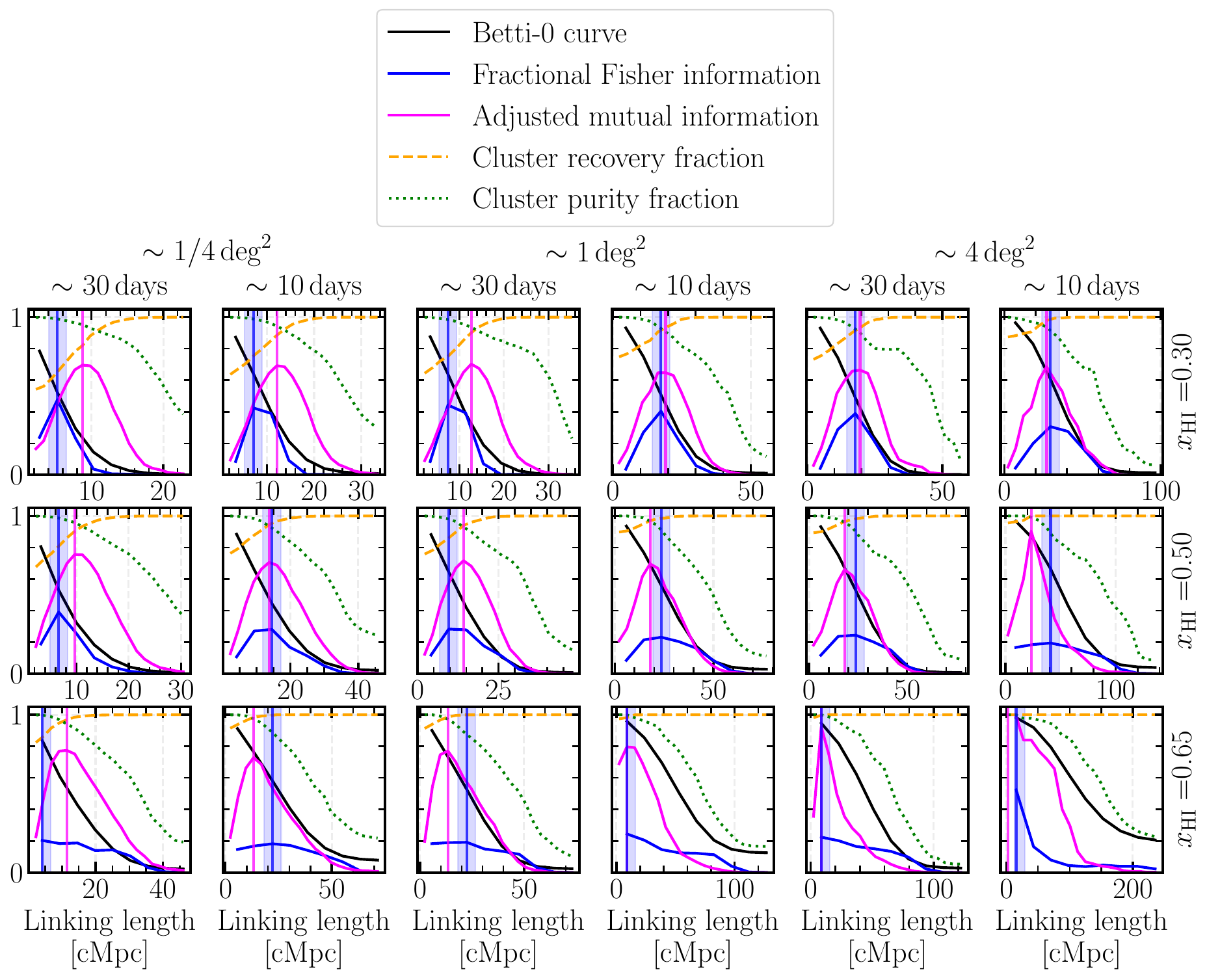}
    \caption{\textbf{The friends-of-friends method achieves good agreement with a per-bubble clustering across all Roman surveys considered, and the linking length which maximizes the similarity between the two clusterings tends to align with the scale which provides the maximum fractional Fisher information using the Betti-0 curve.} Orange dashed and green dotted curves show the cluster recovery and purity fractions when comparing the per-bubble and friends-of-friends clustering as a function of scale. Magenta curves show the AMI between the friends-of-friends clustering and the per-bubble clustering as a function of scale, and vertical lines show the linking length where the AMI is maximized. Blue curves show the fractional Fisher information per scale bin for the Betti-0 curve, vertical lines show the bin where the fractional Fisher information is maximized, and the shaded region shows the bin width. In all cases, the cluster recovery fraction and purity fractions are $\gtrsim 0.80$ at the linking length where the AMI is maximized (and in many cases higher), and the linking length of maximum AMI also tends to align with the bin where the fractional Fisher information is maximized. }
    \label{fig:AMI}
\end{figure}

The mutual information is a measure of how informative one variable is about another; that is, how much knowing one variable reduces uncertainty on the other \cite{Shannon48}. In the case of clusters of points, where we have one ``predicted clustering'' (in our case from friends-of-friends) and one ``true clustering'' (in our case the ideal clustering by ionized bubbles), it quantifies how much the predicted clustering reduces uncertainty in the true clustering. We choose to use the ``adjusted mutual information'' (AMI) which normalizes the mutual information by accounting for the information contained in a random clustering.\footnote{In this case, a ``random'' clustering is assumed to have the same number and size distribution of clusters as the predicted clustering; that is, it can be thought of as random permutations of cluster labels of each point.} The normalization of the AMI means that if our predicted grouping is as (un)informative about the true grouping as a completely random grouping would be, it will have an AMI of $\sim 0$, whereas if the two groupings are identical, the AMI is 1 \cite{Vinh10}. We use \texttt{scikit-learn}'s \texttt{adjusted\_mutual\_info\_score} to compute the AMI \cite{scikit-learn}. In what follows, we compute the AMI between the friends-of-friends clusters at linking lengths given by our bin centers and the per-bubble clusters, averaged across 100 different random undersamplings of LAEs for one of our lightcones (see Section \ref{ss:mock_obs}) for all survey configurations.

In Figure \ref{fig:AMI} we show, as a function of linking length, several quantities for all observational strategies considered in this work and at several values for $x_{\rm HI}$: (\textit{i}) the Betti-0 curve itself, (\textit{ii}) the fractional Fisher information per scale for the Betti-0 curve (see Section \ref{ss:frac_fish}), (\textit{iii}) the adjusted mutual information between friends-of-friends and per-bubble clusterings, and (\textit{iv}) the cluster recovery and (\textit{v}) purity fractions (defined in the previous section). 
 
The peak of the AMI reveals the linking length where the friends-of-friends clustering is most similar to the per-bubble clustering, and as expected from the previous section this occurs at intermediate scales for all but the surveys with the lowest number densities (we discuss this in more detail below). In all cases, the peak AMI value is $\gtrsim 0.5$, though at very high neutral fractions, it approaches 1 in many cases. Moderate values of the AMI are difficult to understand intuitively, in terms of how similar they imply that both clusterings are. Therefore, we turn to the recovery and purity fractions described in the previous section. In general, the linking length corresponding to the peak of the AMI (vertical magenta line) aligns closely with the scale where the recovery and purity fractions intersect and both maintain relatively high values. Although this is not a strict condition for maximizing the mutual information, it is nonetheless unsurprising. In all cases, the recovery and purity fractions at this scale are $\gtrsim 0.80$, and in many cases larger in value, meaning that the majority of LAEs within a given bubble are within a single cluster, and the majority of LAEs within each cluster belong to the same bubble. This indicates that, at the linking length where the AMI is maximized, the friends-of-friends method recovers bubble clusters well.

The linking length which maximizes the AMI (vertical magenta line) also tends to be similar to the scale bin which maximally contributes to the Fisher information from the Betti-0 curve (vertical blue line). This makes conceptual sense, as this represents a transitional scale in the friends-of-friends clustering where the clustering is sensitive to the bubble sizes and separations, therefore rendering the Betti-0 curve sensitive to the changes in clustering induced by ionized bubbles. For the majority of cases, this occurs at an intermediate scale and the fractional Fisher information tends to be clearly peaked. At the highest neutral fractions and areas (and therefore the surveys with the lowest number densities), these occur at the smallest scales and the fractional information is more broadly-distributed across scales. Because the number densities are so low in such cases, there are very few LAEs per bubble (often just one), and so the friends-of-friends clustering best matches the bubbles when the linking length is small. 

We emphasize that the correspondence between these scales occurs across all observations considered in this work, and therefore across a range of global neutral fractions and number densities, indicating that it is not an artifact of the particular number density of a given survey (though of course the physical length where it occurs is dependent on the number density). Therefore, this correspondence and the high level of agreement between the friends-of-friends clustering and ionized bubbles indicates that the Betti-0 curve may serve as a promising constraint of the morphology (rather than simply of the global neutral fraction), and that friends-of-friends or more sophisticated clustering methods may be a promising means with which to constrain individual ionized bubble volumes in wide-area LAE surveys. We leave such studies to a future work.

\section{Conclusions}\label{s:conclusion}

In this work we have provided forecasts for constraints on the global neutral fraction using surveys possible with the Nancy Grace Roman Space Telescope. Our constraints take advantage of the sensitivity of the spatial clustering of LAEs to $x_{\rm HI}$, and in particular we explore the 3-dimensional spatial clustering of LAEs which Roman's WFI grism will be able to observe at $z \gtrsim 7.2$. We have found that:

\begin{itemize}
    \item The Betti-0 curve, a statistic which counts the number of clusters of points as a function of their linking lengths, provides better constraints than either the 2-point correlation function or void probability function, by as much as $\sim 20$--$30\%$ (in relative terms).
    \item In general, the dearth of bright LAEs at high redshifts (and global neutral fractions) means that at fixed exposure times, smaller area but deeper surveys provide better constraints on $x_{\rm HI}$, down to the FOV of the WFI grism ($\sim 1/4$ deg$^2$). Although such surveys suffer from increased uncertainties due to cosmic variance, this is offset by the increased number density of LAEs.
    \item Our fiducial surveys with an ``optimistic'' number density of observed LAEs are able to constrain $x_{\rm HI}$ to within $\lesssim 20\%$ (in absolute terms) with a 10 day exposure, and to within $\lesssim 10\%$ with a 30 day exposure.
    \item Our ``pessimistic'' surveys (based on the normalization necessary to reproduce the SILVERRUSH LAE survey given the same forward-modeling procedure) recover around 1/3 of the LAEs as our ``optimistic'' cases, and therefore provide worse constraints. In such cases, meaningful constraints on $x_{\rm HI}$ are only possible with 10 day exposures at $x_{\rm HI} < 0.50$, while 30 days exposures can still constrain $x_{\rm HI}$ to within $\lesssim 15\%$ (in absolute terms).
    \item Clusters formed using the friends-of-friends algorithm (the clusters counted when computing the Betti-0 curve) have a close correspondence to an ideal clustering where all LAEs within each bubble are linked, and no LAEs in different bubbles are linked. At intermediate linking lengths, the friends-of-friends algorithm is able to produce clusters where $\gtrsim 80\%$ of LAEs within a given bubble are correctly clustered, and $\gtrsim 80\%$ of all LAEs within each friends-of-friends cluster belong to a single bubble (and in many cases produces clusters with agreement better than this). 
    \item The Betti-0 curve gains most of its information from around the same linking lengths as those which produce clusters similar to the ideal, per-bubble clusters, providing intuition as to why the Betti-0 curve is sensitive to $x_{\rm HI}$. This result also indicates that the Betti-0 curve may serve as an effective constraint of the bubble morphology. It also motivates potentially more sophisticated clustering techniques as a way to constrain bubble morphology or even individual bubble volumes in wide-area surveys.
\end{itemize}

Our results indicate that meaningful constraints on $x_{\rm HI}$ are possible with Roman, though the results depend quite strongly on the observed number density of LAEs. The dearth of bright LAEs expected at redshifts available to Roman make constraints difficult, but a dedicated, deep survey could provide the first measurements of wide-area LAE clustering at $z>7$ and allow for constraints of the EoR at these redshifts. In this work, we have only explored constraints possible using LAEs within a single redshift slice. However, better constraints may be possible if the full redshift evolution is considered. As we discussed in the main body of the paper, such constraints would require simulations which span a wide range of parameter space as the redshift evolution would tend to be sensitive to the choice of astrophysics.

\begin{acknowledgments}
M.M.W. and S.R.F. were supported by the National Science Foundation through award AST-2510939. N.T. acknowledges the Italian Ministerial grant PNRR from National Centre for HPC, Big Data and Quantum Computing CUP E53C22000790001, Spoke 3. N.T. acknowledges CINECA award under the ISCRA initiative for providing us access to the LEONARDO supercomputer (IsB30\_IC-diff, project no. HP10B1D1F2, PI: Triantafyllou). N.T.  and A.M. gratefully acknowledge the computational resources of the HPC center at SNS. The authors acknowledge the use of ChatGPT to assist with language editing and code development and de-bugging. All AI-assisted outputs were carefully reviewed and validated by the authors. The authors take full responsibility for all analyses, interpretations, and conclusions presented in this work. This work has made extensive use of the SAO/NASA Astrophysics Data System
(\url{http://ui.adsabs.harvard.edu}), the arXiv e-Print service (\url{http://arxiv.org}), as well as the following softwares: ChatGPT \cite{ChatGPT}, \texttt{matplotlib} \cite{Matplotlib}, \texttt{numpy} \cite{numpy}, \texttt{astropy} \cite{Astropy}, and \texttt{scipy} \cite{Scipy}, \texttt{Corrfunc} \cite{Sinha20}, \texttt{Ripser} \cite{Ripser}, \texttt{Ripser.py} \cite{ripser_py}, \texttt{scikit-image} \cite{scikit-image}, and \texttt{scikit-learn} \cite{scikit-learn}.
\end{acknowledgments}

\appendix
\section{Convergence of Statistics}\label{A:conv}

\begin{figure}
    \centering
    \includegraphics[width=0.9\linewidth]{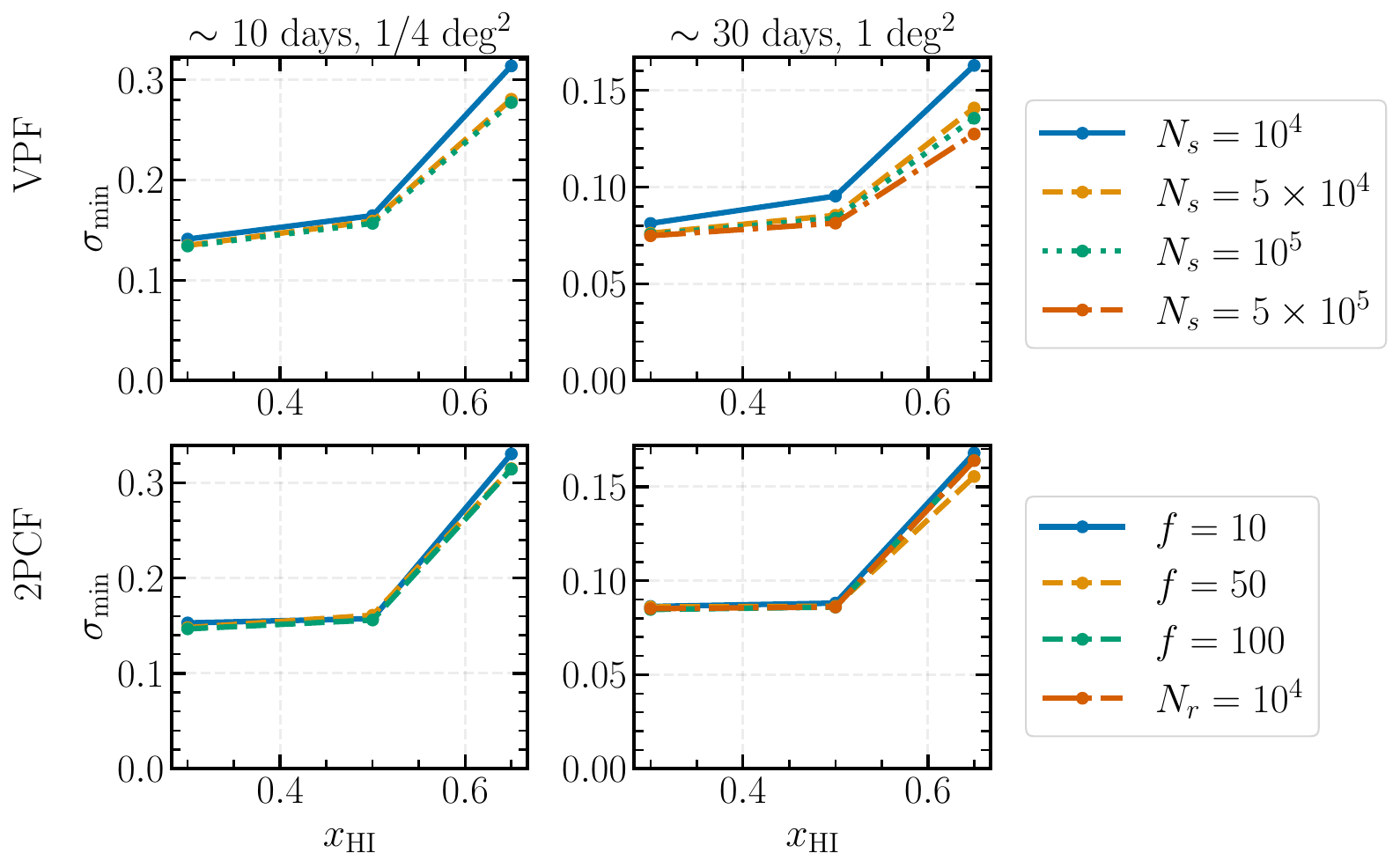}
    \caption{\textbf{A convergence test for the VPF and 2PCF for each of our fiducial surveys.} Top panels show $\sigma_{\rm min}$ when using the VPF for each of the two fiducial surveys (columns), and bottom panels show the same for the 2PCF. Linestyles and colors show results for different numbers of randomly-placed spheres ($N_s$; in the case of the VPF), and ratio of number of LAEs to number of random points ($f$; in the case of the 2PCF). For the 2PCF and the 30 day, 1 deg$^2$ survey, we also show results for a fixed number of randoms, $N_r = 10^4$. In this case, the number of LAEs for $x_{\rm HI} = 0.3$, 0.5, and 0.65 is 374, 152, and 42 respectively, and so this value increases the number of randoms at the $x_{\rm HI} = 0.65$ compared with $f = 100$ by about a factor of 2. This was done to test convergence at the highest $x_{\rm HI}$ values.}
    \label{fig:conv}
\end{figure}

In Figure \ref{fig:conv} we show the minimum uncertainties using the VPF and 2PCF at different values for the number of randomly-placed spheres $N_s$ (in the case of the VPF) and the ratio of random points to LAEs $f$ (in the case of the 2PCF) for both fiducial survey configurations. For the 2PCF, we find convergence in the Fisher information by $f=50$ for the 10 day survey, and $f=100$ for the 30 day survey. For the $\sim 1/4$ deg$^2$, 10 day survey, we find that the VPF is converged by $N_s=5\times 10^4$ spheres. For the  $\sim 1$ deg$^2$, 30 day survey, $\sigma_{\rm min}$ still decreases slightly when increasing the number of spheres from $10^5$ to $5\times 10^5$, so it is possible that the VPF is not completely converged by this number of spheres. However, the computational cost of this number of spheres is significant when computing the statistic across all iterations of our simulation, and so we do not increase the number beyond this value. Based on the trends seen in \ref{fig:conv}, we do not expect the information to increase significantly beyond this number.

\begin{figure}
    \centering
    \includegraphics[width=0.9\linewidth]{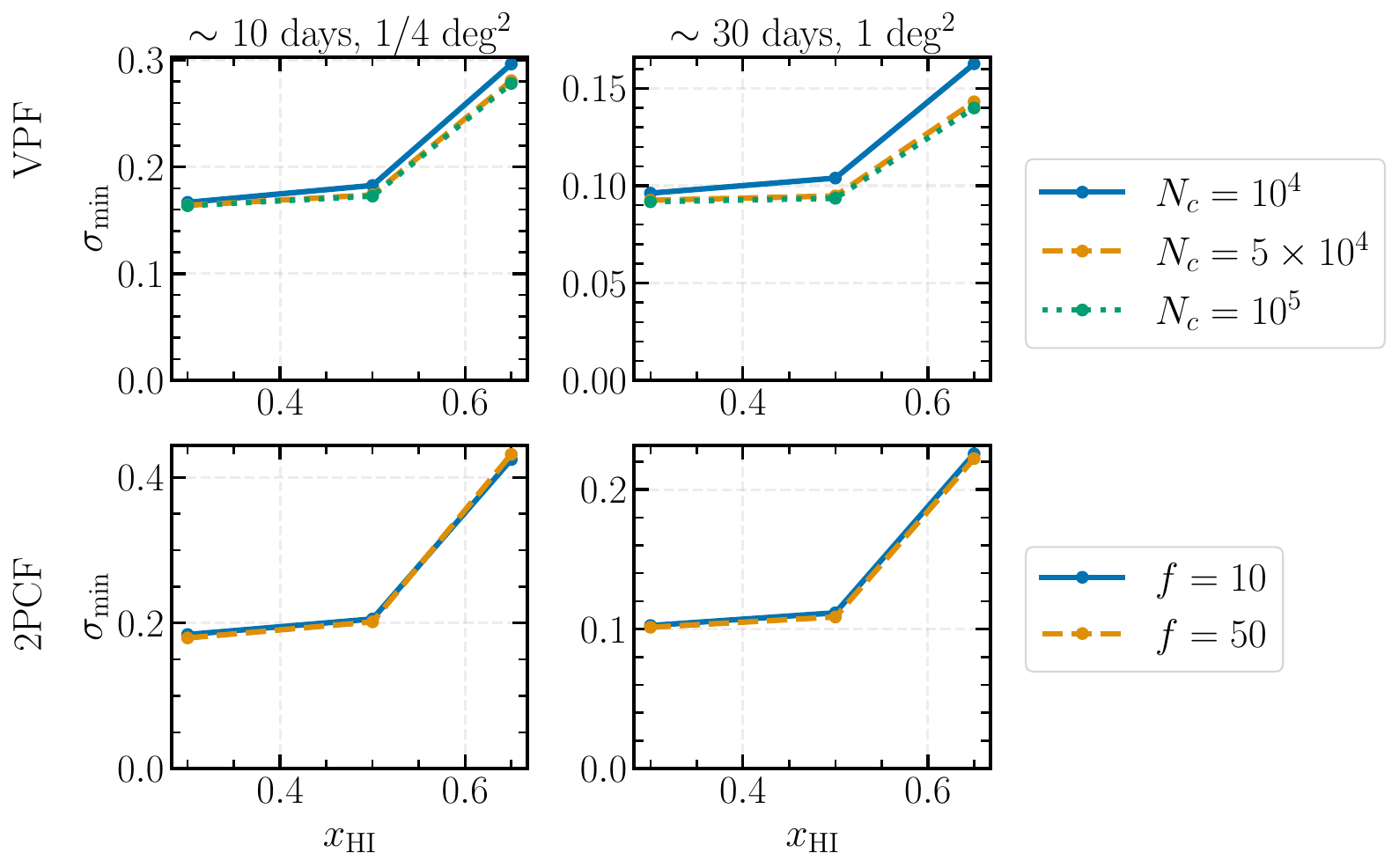}
    \caption{Same as Figure \ref{fig:conv} but for surveys which consider only the 2-dimensional distribution of LAEs within the slice.}
    \label{fig:conv_2d}
\end{figure}

In Figure \ref{fig:conv_2d} we show a similar convergence test for the VPF and 2PCF only considering the 2-dimensional distribution of LAEs. In this case, we find convergence of the VPF by $N_c=5\times 10^4$ and the 2PCF by $f=10$.

\bibliography{bib}{}
\bibliographystyle{JHEP.bst}

\end{document}